%% file: AquaCSI.tex
\pdfoutput=1
\documentclass[sigconf,10pt,nonacm]{acmart}

\usepackage{booktabs}
\usepackage{array}
\usepackage{tikz}
\usetikzlibrary{positioning,arrows.meta,fit,backgrounds,decorations.pathmorphing,calc}
\usepackage{xcolor}
\usepackage{algorithm}
\usepackage{algpseudocode}
\newcommand{\sys}{AquaCSI}

\setcopyright{none}
\renewcommand\footnotetextcopyrightpermission[1]{}

\newcommand{\appsec}[1]{\refstepcounter{subsection}\textbf{\thesubsection~#1.}~}

\begin{document}

\title[\sys]{\sys: Water Conductivity from a Phone and a Commodity Wi-Fi
Access Point}

\author{Ishtiaque Ahmed Showmik}
\email{showmik.1@osu.edu}
\affiliation{%
  \institution{The Ohio State University}
  \city{Columbus}
  \state{Ohio}
  \country{USA}}

\author{Kannan Srinivasan}
\email{kannan@cse.ohio-state.edu}
\affiliation{%
  \institution{The Ohio State University}
  \city{Columbus}
  \state{Ohio}
  \country{USA}}

\begin{abstract}
Saltwater intrusion and flooding are degrading drinking-water sources across densely populated
deltas and coasts. Most of this water is never tested: even conductivity, its simplest quality
indicator, requires a probe that is rarely available. We present \sys{}, an early-warning screen for ionic contamination that measures water conductivity with a commodity smartphone and Wi-Fi access point. A container of water placed on the phone sits in the reactive near field of its antennas, where dissolved ions raise the water's absorption, as a near-field model explains on both Wi-Fi bands. The access point measures this absorption in the channel state information (CSI) of the phone's acknowledgements, so the phone needs no CSI support. \sys{} reads each sample against two reference waters in identical containers at the same temperature, which cancel the effects of placement, room and container. Seating checks, drift correction and an analytical error budget request a repeat when a container is misplaced or a sample lies near a limit. Without per-room training, \sys{} reads samples of 1.0--7.5~g/L of dissolved solids in three rooms and repeated sessions with a mean absolute error of 0.33~g/L (0.69~mS/cm) and makes no incorrect decision at water-use class limits. It flags natural brackish water and seawater above the 1~g/L freshwater limit. Across four smartphone models from two manufacturers, the mean absolute error is 0.34~g/L.
\end{abstract}


\maketitle

\section{Introduction}
\label{sec:intro}

More than two billion people lack safely managed drinking
water~\cite{jmp}, and most of the water they consume is never analysed:
laboratory analysis requires sample transport and trained personnel, and even a
portable probe is seldom available at the point of collection.
Electrical conductivity is a standard indicator of water
quality~\cite{standardmethods}; it converts to total dissolved solids (TDS) through a
factor that depends on the water's composition~\cite{rusydi} and is constant within a source. TDS has an aesthetic US drinking-water standard of 500~mg/L~\cite{epasdwr} but no health-based WHO value~\cite{whotds,whogdwq}; a rise above a source's
baseline, however, signals a discharge or other contamination~\cite{epacond}.

The need is most acute where saline water intrudes into drinking-water sources.
In coastal Bangladesh, drinking-water sodium from saline intrusion~\cite{shammi} is associated with raised blood pressure~\cite{scheelbeek} and hypertension in pregnancy~\cite{khanbd}, and river salinity is projected to
increase~\cite{dasguptariver}. In Florida, storm surge and an
advancing saltwater front salinise aquifers~\cite{xiao2019,zhang2025}, and
after Hurricane Idalia, health officials advised that flooded private wells be disinfected and tested~\cite{fldohwell}. Because seawater contains tens of grams of dissolved
solids per litre~\cite{usgssaline}, even a minor admixture raises the TDS by grams per
litre and crosses established water-use limits~\cite{usgssaline,nrclivestock}. \sys{} screens for such contamination: it reports whether a sample's TDS has risen above a threshold, such as the source's baseline or a water-use class limit, and leaves full water analysis to a laboratory.

Wi-Fi infrastructure could make such a measurement practical: an estimated 21
billion Wi-Fi devices were in use in 2024~\cite{wifialliance}, and water is a strong radio-frequency
absorber~\cite{kaatze,kleinswift}. If an access point (AP), which receives on multiple chains per band~\cite{ap755}, resolves that absorption in the channel state information (CSI) of its link to a phone beneath a container of water, the existing link measures conductivity without a dedicated sensor. Unlike a conductivity meter, which must be procured and maintained at every point of collection, \sys{} adds no hardware where a CSI-capable access point and phones are present; it requires only reference solutions, such as sea salt weighed into tap water, which a meter's calibration also needs and which calibrate \sys{} in place.

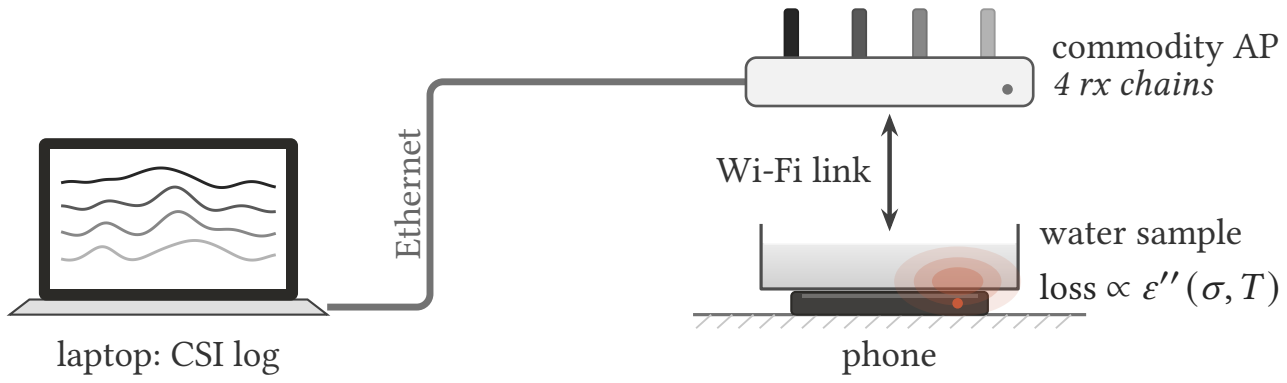
\begin{figure}[t]
  \centering
  \input{figures/testbed}
  \caption{\textbf{The \sys{} setup} (not to scale): a container of water on a phone; the AP measures CSI per chain.}
  \label{fig:teaser}
\end{figure}

Prior radio-frequency sensing of liquids has largely classified
a liquid among prepared candidates or, to quantify a property, confined the liquid in a fixture (\S\ref{sec:related}). This paper determines what a
commodity Wi-Fi link can measure about a liquid, and what limits the measurement, when the placement of phone, container and access point is uncontrolled (Fig.~\ref{fig:teaser}).

\textbf{Near-field absorption makes the ions observable.} A container resting
on a phone lies within millimetres of its antennas, in their reactive near
field, where the water dissipates power in proportion to its dielectric loss
$\varepsilon''$, which dissolved ions increase. The received power in both bands
falls linearly with the ionic concentration, as a near-field model with one coupling coefficient per band predicts; a transmission model fits worse. From the geometry alone, a full-wave simulation reproduces the measured 2.4~GHz coupling for one placement and water depth (\S\ref{sec:mechanism},
App.~\ref{sec:fdtd}).

\textbf{One reading cannot determine the TDS.} The water also perturbs the
phone's radiation pattern, and across placements this perturbation changes the CSI by more than the whole TDS range of interest does. Because the ions alter mainly the loss, they attenuate
the CSI elements in proportions fixed by the geometry: at an unseen placement,
no CSI contrast separates the ionic term from the pattern term
(Fig.~\ref{fig:nearfield}d; \S\ref{sec:feasibility}).

\textbf{Calibration against a reference cancels the common terms.} At a given
temperature, solutions across the range of interest differ in real
permittivity by only a few percent, so a reference and a sample poured in equal
volumes into identical containers and placed in the same position on the phone
perturb the radiation pattern alike. \sys{} reads the sample against a reference
solution of known TDS at the same temperature, placed before and after it on the
same mark; the interpolated step cancels placement, room, container, link gains and the
pure-water (Debye) loss and isolates the ionic term (Fig.~\ref{fig:nearfield}e). A second reference measures in situ the coupling, which scales the step and depends on the room,
so the step converts to TDS in closed form, without phone calibration,
an empty-phone measurement or a fixture. Two seating checks reject a substituted container,
most harmful container misplacements and a relocated setup (\S\ref{sec:checks}), and
an error budget requests a further reading near a limit.

\textbf{On the home channel, the phone needs no special support.} The access point measures the phone's link-layer acknowledgements, so the phone needs no CSI support (\S\ref{sec:ack}) and, on the access point's home channel, no transmit-power control: four commodity smartphones of two makers and three model years read at their own transmit power with a mean absolute error of 0.34~g/L (Table~\ref{tab:phones}, \S\ref{sec:stock}). Only when the access point switches channels does the phone's power control respond to the water; the app then holds the transmit power (hold mode, which requires system-app privileges).

\textbf{A reading takes three placements.} At a screening point, such as a clinic or a school, a user places the
reference, the sample and the reference again on a mark on the phone, then a second reference; the
app reports, for each limit, whether the sample lies above or below it or must
be measured again; it also flags natural brackish water (\S\ref{sec:natural}).

\textbf{Contributions.}
\begin{itemize}
\item \emph{Sensing mechanism} (\S\ref{sec:physics}). To our knowledge, the
  first measurement of water conductivity through a commercial off-the-shelf (COTS) access point and a commodity smartphone, explained by near-field absorption and consistent, at one water depth, with a full-wave
  simulation at 2.4~GHz.
\item \emph{Identifiability limit} (\S\ref{sec:feasibility}). Without a fixture, no single reading determines conductivity: an element model predicts this limit, and nine placements confirm it for every CSI
  observable and learned regressor evaluated.
\item \emph{Reference-calibrated reading} (\S\ref{sec:reading}). Two reference
  solutions cancel the placement-dependent terms and measure the coupling in
  situ.
\item \emph{Device independence} (\S\ref{sec:stock}). On the home channel, four smartphones read at their own transmit power with a mean absolute error of 0.34~g/L, including two whose power control responds to the water under channel hopping.
\item \emph{System and evaluation} (\S\ref{sec:implementation},
  \S\ref{sec:eval}). A mean absolute error of 0.33~g/L across the screening range in three rooms and repeated sessions (0.40~g/L with the design frozen on development data); 73\% of screening decisions made from one reading, all of them correct; and tests of seating, volume, container, temperature, movement and traffic.
\end{itemize}

\section{Background: near-field absorption}
\label{sec:physics}

\subsection{Dielectric model}

At microwave frequencies, the imaginary part of water's relative permittivity
is a Debye relaxation plus a conductive term from the dissolved ions,
\begin{equation}
\varepsilon'' (\omega) = \underbrace{\frac{(\varepsilon_s-\varepsilon_\infty)\,\omega\tau}
{1+(\omega\tau)^2}}_{\text{Debye background}} \;+\;
\underbrace{\frac{\sigma}{\omega\varepsilon_0}}_{\text{ionic}},
\label{eq:debye}
\end{equation}
where $\varepsilon_s$ and $\varepsilon_\infty$ are the static and
high-frequency permittivities and $\tau$ is the relaxation time; $\varepsilon_s$ and $\tau$ increase
as the temperature falls, whereas $\varepsilon_\infty$ is nearly constant~\cite{kaatze,ellison,kleinswift,meissnerwentz}. The
conductivity at the water's temperature is
$\sigma(T) = \sigma_{25}\,[1+\beta(T-25^\circ\mathrm{C})]$, with $\beta\approx2$\% per $^\circ$C~\cite{standardmethods}. Because water-use classes and bottled-water
labels are expressed in TDS, the analysis uses the TDS $x$ that our reference meter reports,
related to conductivity as $\sigma_{25} \approx x/4.7$~S/m with $x$ in g/L, for
solutions prepared with sea salt (\S\ref{sec:eval}; natural waters: 0.55--0.7~g/L per mS/cm~\cite{standardmethods}). The ionic term is
linear in TDS,
\begin{equation}
\frac{\partial\varepsilon''}{\partial x} = \frac{1}{4.7\,\omega\varepsilon_0},
\label{eq:dedx}
\end{equation}
and decreases as $1/f$, whereas the Debye background increases with frequency,
so the ions alter a larger share of $\varepsilon''$ at 2.4~GHz than at 5~GHz.
Across the range of interest, $\varepsilon'$ varies by a few percent
(Fig.~\ref{fig:nearfield}c).

\textbf{Transmission through the sample is negligible.} A wave traversing 3~cm of pure water loses at least 17~dB at 2.4~GHz and 44~dB at 5~GHz (App.~\ref{sec:nfit}); the signal propagates around the sample, which is sensed only near an antenna.

\subsection{Near-field absorption}
\label{sec:nearfield-model}

\begin{figure*}[t]
  \centering
  \includegraphics[width=\textwidth]{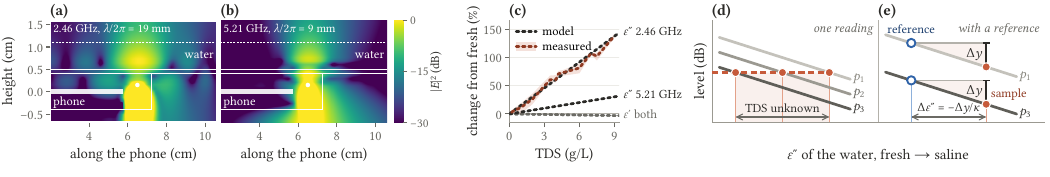}
  \caption{\textbf{Near-field absorption.} (a,b)~Full-wave $|E|^2$; (c)~$\varepsilon'$, $\varepsilon''$ vs TDS, model, measured; (d,e)~one reading is ambiguous, the step is not.}
  \label{fig:nearfield}
\end{figure*}

Water within a few millimetres of an antenna occupies its reactive near field,
where it dissipates
$P_{\mathrm{abs}} = \tfrac12\omega\varepsilon_0\int \varepsilon''|\mathbf E|^2\,dV$;
to first order in the loss, the change in received power (in dB) is
linear in $\varepsilon''$, and \sys{} linearises this relation about the
reference. In a full-wave simulation of a phone beneath a water layer, 86\%
(2.46~GHz) and 94\% (5.21~GHz) of the power absorbed in the antenna plane is
dissipated within 1~cm of the antenna (Fig.~\ref{fig:nearfield}a,b). For a
placement $p$ of phone, container and access point, the change in received
power in band $f$ relative to the empty phone is
\begin{equation}
y_{p,f}(\sigma, T) = A_{p,f} - \kappa_{p,f}\,\varepsilon''(f,\sigma,T),
\label{eq:nearfield}
\end{equation}
where $A_{p,f}$ aggregates the real-permittivity effects (antenna
detuning, reflection, pattern perturbation) and
$\kappa_{p,f}$ (dB per unit $\varepsilon''$) is the coupling of the
near field to dissipation in the water. Both depend on the phone and the
geometry but not on the TDS, apart from the small variation of $\varepsilon'$
(\S\ref{sec:identifiability-theory}); second-order terms are absorbed into $\kappa_{p,f}$ (App.~\ref{sec:nfit}).

\subsection{The measured response}
\label{sec:mechanism}

At the laboratory placement, TDS increments reduce the total received
power in both bands; the measured series is consistent with
Eq.~\ref{eq:nearfield}, and at M1 (\S\ref{sec:block}) the levels from 0.28 to 9.0~g/L depart from a line by at most 0.17~dB, below the step noise (App.~\ref{sec:nfit}). A full-wave simulation matches the coupling of this placement (0.29--0.30 against 0.311, for a 0.6~cm water layer). The best-fitting transmission
model yields $\chi^2 = 45$, with slopes of $-0.83$ and $-0.26$~dB per S/m against $-2.36$ and $-1.69$ measured: the water absorbs
most of the transmitted power, leaving little for the ions
to modulate.

\section{Feasibility: the limits of a single reading}
\label{sec:feasibility}

\subsection{Identifiability of a single reading}
\label{sec:identifiability-theory}

The water perturbs the link through two mechanisms: its dielectric loss, which
the ions increase, dissipates part of the power before radiation, and
its real permittivity of about 78, barely altered by the ions, reshapes
the radiation pattern.

\begin{table}[t]
  \caption{5~GHz observables: change per g/L of TDS and r.m.s.\ change on repositioning a container (one placement); Ratio: the TDS (g/L) a repositioning mimics (unrounded). Prior signature: one filling; $m$: after a TDS change and a repositioning.}
  \label{tab:features}
  \centering\footnotesize
  \setlength{\tabcolsep}{2.5pt}
  \begin{tabular}{@{}l l rrr@{}}
    \toprule
    Observable & Unit & TDS & Repos. & Ratio \\
    \midrule
    Chain-mean power          & dB         & $-0.29$  & 0.50 & 1.7 \\
    Power along prior signature & dB       & $-0.38$  & 0.25 & 0.6 \\
    Spectral slope            & dB/10~MHz  & $-0.017$ & 0.09 & 5.3 \\
    RMS delay spread          & ns         & $-0.45$  & 1.6  & 3.5 \\
    Antenna 2 / antenna 1     & dB         & $-0.27$  & 0.99 & 3.7 \\
    Packet-to-packet spread   & dB         & $-0.006$ & 0.20 & 34 \\
    \midrule
    Inter-chain phase         & rad        & 0.07     & 0.07 & -- \\
    Seating score $m$ (value) & --         & 0.993    & 0.988 & -- \\
    \bottomrule
  \end{tabular}
\end{table}

\textbf{An element model.} An access point resolves the link into elements
$i$: AP chains, subcarriers, channels and, at 80~MHz, the phone's two antennas
(\S\ref{sec:artefacts}). To first order in the loss, the channel of
element $i$ is
$H_i = \sqrt{\eta_i}\,e^{j\phi}G_i$: the water absorbs a fraction $1-\eta_i$ of the power the
element carries, $\phi$ is the per-packet carrier and timing
phase, and the radiated channel $G_i$ depends on the water only through
$\varepsilon'$ and the geometry $g$ of phone, container and room. Against the
empty phone ($G_i^{0}$), with $10\log_{10}\eta_i = -\kappa_i\varepsilon''$
(\S\ref{sec:nearfield-model}),
\begin{equation}
y_i = a_i(\varepsilon', g) - \kappa_i(g)\,\varepsilon'', \qquad
a_i = 10\log_{10}\big(|G_i|^2/|G_i^{0}|^2\big),
\label{eq:element}
\end{equation}
and Eq.~\ref{eq:nearfield} is its mean over elements, with $A = \bar a$ and $\kappa = \bar\kappa$. The
first term is the pattern, the second the loss.

\textbf{The ions act in proportions fixed by the geometry.} Dissolved ions enter
Eq.~\ref{eq:element} mainly through $\varepsilon''$, shifting element $i$ by
$\partial y_i/\partial x = -\kappa_i(g)\,\partial\varepsilon''/\partial x$,
up to the $1/f$ of Eq.~\ref{eq:dedx} (1.5\% across 80~MHz) and a
small change of $a_i$ through $\varepsilon'$. The coupling $\kappa_i$ differs between
elements, because the phone's two antennas absorb differently and each AP chain receives its own mixture of
them (0.08--0.39 per chain at 2.4~GHz, App.~\ref{sec:fdtd}), and between bands and placements, but at a
fixed geometry it does not depend on $x$: the ions change the elements in fixed
proportions, linearly in TDS. Two consequences follow.
\begin{itemize}
\item \emph{No contrast identifies the TDS at an unseen placement.} Inter-chain and inter-antenna
  phase, spectral shape or slope, antenna ratio, delay profile and spatial
  signature all compare elements; the mean ionic change cancels, and the remainder scales with the differences between the $\kappa_i$, unknown at an unseen placement (App.~\ref{sec:features}).
\item \emph{Every statistic that retains the ionic change also retains the pattern.} Any
  power measurement contains $\bar a$, which varies with $g$ (App.~\ref{sec:features}); the
  placement spread (\S\ref{sec:identifiability}) is the spread of
  $\bar a$, the mean over every resolved element, so averaging within a placement cannot reduce it.
\end{itemize}
Table~\ref{tab:features} confirms both: repositioning changes every level observable as much as 0.6--34~g/L of TDS, and the contrasts do not separate the two, so a single reading at an unseen placement does not determine $x$
(Fig.~\ref{fig:nearfield}d).

\textbf{Calibration against a reference cancels the pattern.} Two liquids of equal volume in
identical containers on the same mark on the phone share $g$; their small difference in $\varepsilon'$ is absorbed into $\kappa$ (App.~\ref{sec:nfit}). The step from a reference of known TDS $x_r$ to the sample of unknown TDS $x_u$ at a
common temperature is then
\begin{equation}
\Delta y = -\kappa\,\big[\varepsilon''(x_u) - \varepsilon''(x_r)\big]
= -\frac{\kappa\,(x_u - x_r)}{4.7\,\omega\varepsilon_0},
\label{eq:step}
\end{equation}
in which both the pattern and the Debye background cancel
(Fig.~\ref{fig:nearfield}e); a second reference measures $\kappa$ in place (\S\ref{sec:reading}).

\subsection{One reading does not transfer between placements}
\label{sec:identifiability}

\begin{figure*}[t]
  \centering
  \includegraphics{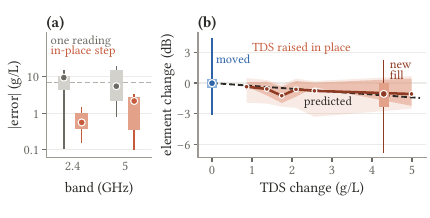}\hfill
  \includegraphics{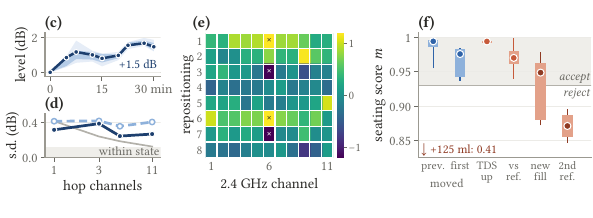}
  \caption{\textbf{One reading and the null block.} (a)~One reading vs in-place step, held-out placement (dashed: 7~g/L); (b)~element vs TDS change (dashed: predicted); (c--f)~null block, nine seatings: level, step s.d.\ (solid: drift-corrected), step per channel (dB; $\times$: beyond $\pm$1.2~dB), seating score $m$ (\S\ref{sec:checks}; median, IQR, range).}
  \label{fig:placement}\phantomsection\label{fig:null}
\end{figure*}

Within each placement, TDS lowers the level along near-parallel lines, offset between placements by several dB
(Fig.~\ref{fig:placement}a). Solving Eq.~\ref{eq:nearfield} for
$A_{p,f}$ with the median coupling over the nine placements gives $\mathrm{sd}(A_{p,f}) = 2.8$ and 2.7~dB at 2.4 and 5~GHz: the placement alone shifts one reading by the equivalent of 10 and 9.5~g/L (1~s.d.), several times the range of interest. The nine placements (one in the laboratory, eight in a home, 0.3--2~m, two fill volumes) spread as much within each volume as over all.

\textbf{Learned regressors do not recover the TDS.} Ridge regression, a random forest, nearest neighbours and a linear fit of the element mean, trained on the element changes against the empty phone (24 elements at 2.4~GHz, 104 at 5~GHz; 0.13--6.9~g/L) at eight placements and scored at the ninth, err by 1.5--1.9~g/L, comparable to the 1.80~g/L of predicting the mean training TDS. Trained and tested at one placement (the meeting room M1 of \S\ref{sec:method}, leaving out one session at a time), they err by 0.49--0.77~g/L against 2.78~g/L for the mean predictor: they learn the placement, which a reference measures directly, but need many labelled samples per site.

\textbf{Observables beyond band power do not separate the ions.} Each TDS increment shifts the element mean by about the predicted common shift, while the elements scatter about it by 1--2~dB, as under a slight repositioning (Fig.~\ref{fig:placement}b). The signature thus verifies the seating (Eq.~\ref{eq:gate}), not the sample.

\subsection{Noise between captures: a null block}
\label{sec:null}

The error of a calibrated reading is set by the change between captures, which in-place measurements do not observe. At a new placement (AP 1.5~m away, line of sight), a container of tap water is placed on its mark repeatedly over 30~min, lifted off between captures, so every step is noise (App.~\ref{sec:nullapp}); the level drifts by 1.5~dB (Fig.~\ref{fig:null}c). On channel~11, the step between consecutive captures has a standard deviation of 0.42~dB, and 0.32~dB (1.1~g/L at the development sensitivity of 0.28~dB per g/L, App.~\ref{sec:steps}) against a reference interpolated between the captures before and after it (\S\ref{sec:artefacts}; Fig.~\ref{fig:null}d); this is the step noise $\delta_{\mathrm n}$ of one reading, and the budget uses 0.32~dB when a reference capture follows the sample and 0.42~dB when none does. Within a capture, the two visits of the channel hop agree to 0.17~dB, so the variation between captures (the seating and slow changes of the link, \S\ref{sec:choices}), not packet noise, sets the step noise: repeated captures reduce it, and longer captures help only over minutes. Every repositioning passes the signature check (\S\ref{sec:checks}) against the previous capture, so \sys{} compares each container with the one before it.

\section{Design}
\label{sec:reading}

\subsection{Overview and user protocol}
\label{sec:overview}

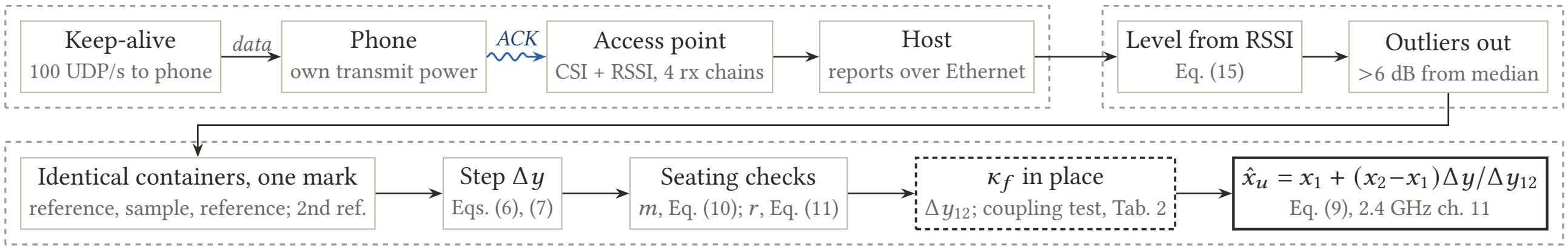
\begin{figure*}[t]
  \centering
  \input{figures/pipeline}
  \caption{\textbf{\sys{}.} The AP measures acknowledgements; a seating-checked step, scaled by the measured coupling (dotted), gives the TDS.}
  \label{fig:pipeline}
\end{figure*}

\begin{algorithm}[t]
  \caption{Reference-calibrated reading}
  \label{alg:swap}
  \small
  \begin{algorithmic}[1]
    \Require first reference $\mathcal C_1$ (TDS $x_1$) before the sample $\mathcal C_u$ and optionally after it, second reference $\mathcal C_2$ ($x_2$), each captured on the 2.4~GHz home channel and at 5~GHz
    \Ensure TDS estimate $\hat x_u$, or a request to reposition
    \State scale every $h_{\ell,q}(k)$ to $\mathrm{RSSI}_{\ell,q}$ \Comment{Eq.~\ref{eq:agc}}
    \State drop 10 reports per channel change and ${>}6$~dB outliers \Comment{\S\ref{sec:artefacts}}
    \State $\mathbf w_L(k)\gets$ principal eigenvector of $\sum_\ell\mathbf h_\ell(k)\mathbf h_\ell(k)^H$
    \State $m\gets\overline{|\mathbf w_1(k)^H\mathbf w_u(k)|}_k$ \Comment{5~GHz, Eq.~\ref{eq:gate}}
    \State \textbf{if} $m<0.93$ \textbf{then return} \textsc{reposition}
    \State $P_i(L)\gets$ mean power per chain $\times$ 8-subcarrier bin
    \State $\Delta y,\Delta y_{12}\gets$ steps of $\mathcal C_u$, $\mathcal C_2$ from $\mathcal C_1$ \Comment{Eq.~\ref{eq:aba}}
    \State \textbf{if} $S<0.1$~dB per g/L \textbf{then return} \textsc{no coupling} \Comment{Tab.~\ref{tab:failures}}
    \State \textbf{if} $r>1.16$~dB \textbf{then return} \textsc{reposition} \Comment{Eq.~\ref{eq:saltfit}}
    \State \Return $\hat x_u\gets x_1+(x_2-x_1)\,\hat\rho$, $\hat\rho=\Delta y/\Delta y_{12}$ \Comment{Eq.~\ref{eq:twoanchor}}
  \end{algorithmic}
\end{algorithm}

Figure~\ref{fig:pipeline} and Algorithm~\ref{alg:swap} summarise the reading, which a host or the access point computes from the CSI; \S\ref{sec:artefacts}--\S\ref{sec:checks} define its steps, including the seating score $m$ and the residual $r$. Because an incorrect reading is more harmful than none, each stage tests for the observed failure modes and requests a repeat (Table~\ref{tab:failures}).

\textbf{Protocol.} The user fills two identical, transparent, flat-bottomed containers whose base covers the phone (App.~\ref{sec:containers}) with equal volumes of a reference of known TDS and of the sample; the flat bottom keeps the water within the reactive near field (App.~\ref{sec:swap}). The mark is a keyed tray or outline on the phone that admits the container in one position and orientation only; how a container sits on it is its seating. The user places the reference, the sample and the reference again on the mark, for one capture each on the 2.4~GHz home channel and at 5~GHz; a second reference in a third identical container measures the coupling. Terms: a \emph{report} is one acknowledgement's CSI; a \emph{capture}, one container on the mark; a \emph{reading}, one reference--sample--reference sequence; a \emph{cycle}, its repetition; a \emph{session}, new fillings.

\textbf{Deployment requirements.} A deployment requires an access point that
exports CSI (\S\ref{sec:acquisition}); the reading app, which needs no privileges on the home channel (\S\ref{sec:stock}) and hold mode only across channels (App.~\ref{sec:deployapp}); containers filled to within 2~ml, to a fill line
or by mass (App.~\ref{sec:volume}); a mark that also fixes the phone (\S\ref{sec:seaterr}); and
reference solutions that need not be measured on site. A reading and its second reference take four captures (\S\ref{sec:null}; 10~s at 2.4~GHz, 15~s at 5~GHz in \S\ref{sec:seaterr}), a few minutes with handling.

\subsection{Acquisition without CSI on the phone}
\label{sec:ack}

\textbf{Unicast traffic sustains the uplink.} The access point measures the phone only when it transmits, and an idle phone enters power save. The host therefore sends the phone 100 small UDP datagrams per second to a closed port; each frame elicits a link-layer acknowledgement, which the access point measures, and the traffic prevents power save.

\textbf{The uplink carries the reading.}\label{sec:link} The water is a passive, linear and reciprocal load, so it changes uplink and downlink power alike (Eq.~\ref{eq:links}, App.~\ref{sec:linkapp}). \sys{} uses the uplink because the access point resolves it into four chains and every subcarrier, whereas a phone reports a single received signal strength indicator (RSSI); because it is reported identically for every phone; and because the phone's transmit power, the only quantity the phone must keep fixed, stays fixed on the home channel without its support (\S\ref{sec:stock}).

\subsection{Measuring the step}
\label{sec:artefacts}

One g/L of TDS changes the received level by 0.3--1~dB, depending on the placement, so the reading must be insensitive to every other effect
that changes the CSI by tenths of a dB.

\textbf{The RSSI sets the level.} \sys{} takes the level of each receive chain from its
RSSI and the shape across subcarriers from the CSI, which commodity receivers
report after automatic gain control: every chain of every packet is
rescaled to that chain's RSSI (Eq.~\ref{eq:agc}), whose whole-dB quantisation the packet-to-packet fluctuation dithers (App.~\ref{sec:rssiapp}). Packets more than 6~dB from the median are discarded: those below
come from a second transmit state of the phone, those above are isolated
corrupt reports. The level is thus in effect a per-chain RSSI; the CSI serves the seating checks.

\textbf{The phone transmits from both antennas,} the second with the cyclic shift of $-200$~ns that 802.11 specifies for non-HT frames such as acknowledgements~\cite{ieee80211}; the resulting 5~MHz spectral ripple cancels in the step unless the transmit configuration changes between captures (App.~\ref{sec:csdapp}).

\textbf{The step uses an interpolated reference.} Each capture $L$
yields the mean power $P_i(L)$ of every element $i$ in the set $\mathcal I$ of
AP chains and bins of eight adjacent subcarriers. The level of the capture is the mean over
elements,
\begin{equation}
y_L = \frac{1}{|\mathcal I|}\sum_{i\in\mathcal I} 10\log_{10} P_i(L)~\mathrm{dB},
\label{eq:paired}
\end{equation}
which weights chains and subbands equally, so no strongly received chain dominates. The
reference is measured at $t_r^-$ and $t_r^+$, before and after the sample (subscript $u$) at
$t_u$, and the step is taken against the reference level interpolated to $t_u$,
\begin{equation}
\Delta y = y_u - \hat y_r(t_u),\qquad
\hat y_r(t_u) = y_r^- + \frac{t_u-t_r^-}{t_r^+-t_r^-}\,(y_r^+-y_r^-),
\label{eq:aba}
\end{equation}
which estimates the step of Eq.~\ref{eq:step} and removes linear drift; when only the preceding reference is read, $\hat y_r(t_u) = y_r^-$. A change $|y_r^+-y_r^-|$ above
1.2~dB, about three times the between-capture step s.d.\ (\S\ref{sec:null}), indicates excessive drift or a reseated reference, and the sequence is repeated.

\textbf{One channel carries the reading.} The ionic term is frequency-independent (App.~\ref{sec:features}), so any channel can carry the reading; \sys{} uses the access point's home channel (channel~11 here, at the upper edge of the band), on which the phone is associated, so the reading needs no channel switch (App.~\ref{sec:channels} compares a channel hop).

\subsection{Measuring the coupling in place}
\label{sec:coupling}

With the sensitivity $S_f$, Eq.~\ref{eq:step} gives the sample
from the measured step of Eq.~\ref{eq:aba} as
\begin{equation}
\hat x_u = x_r - \frac{\Delta y}{S_f},\qquad
S_f = \frac{\kappa_f}{4.7\,\omega\varepsilon_0},
\label{eq:estimator}
\end{equation}
which requires the placement-dependent coupling (\S\ref{sec:three}). Applying Eq.~\ref{eq:step} to the steps from the first reference $x_1$ to the sample, $\Delta y$, and to a second reference of known TDS $x_2$ on the same mark, $\Delta y_{12}$, gives
\begin{equation}
\hat x_u = x_1 + (x_2 - x_1)\,\hat\rho,\qquad \hat\rho = \frac{\Delta y}{\Delta y_{12}},
\label{eq:twoanchor}
\end{equation}
where $\hat\rho$ is the sample's position between the references and $\kappa$ cancels, so the estimate needs no calibration for the phone or the placement; and because $S_f$ scales with the conductivity at the water's temperature, $\sigma(T)$, rather than $\sigma_{25}$ (\S\ref{sec:physics}), a second reference at the sample's temperature measures it there.

\subsection{Seating checks}
\label{sec:checks}

\textbf{A spatial signature checks the seating.} Eq.~\ref{eq:step} requires equal $g$. Let
$\mathbf w_L(k)$ be the principal eigenvector of the packet-averaged
$4\times4$ spatial covariance $\mathbf R_L(k)$ of capture $L$ on subcarrier $k$;
the seating score, averaged over subcarriers, is
\begin{equation}
m = \overline{|\mathbf w_r(k)^H\mathbf w_u(k)|}_k .
\label{eq:gate}
\end{equation}
Because the ions scale $\mathbf R_L(k)$ by a near-common factor (App.~\ref{sec:features}) and the covariance removes $\phi$, $m$ responds to TDS only through $\varepsilon'$ (Fig.~\ref{fig:null}f).
\sys{} computes $m$ at 5~GHz, where 208 subcarriers and the shorter
wavelength make it most sensitive, and requests repositioning if
$m<0.93$ (the signature check). On the development data (\S\ref{sec:null}, App.~\ref{sec:fills}), every repositioning of one filling scores at least 0.937 and every change of container or volume at most 0.90; the threshold lies between.
The score detects large channel changes (App.~\ref{sec:phonemove}): a changed container,
a fill volume off by 12\% or more (App.~\ref{sec:volume}), a relocated setup or a displaced phone (\S\ref{sec:seaterr}).

\textbf{The conductivity-consistency check detects displacement.} The second reference (Eq.~\ref{eq:twoanchor}) also shows how the elements respond to a change of
water on the mark: a change of conductivity changes every element of Eq.~\ref{eq:paired} in the
fixed proportions of the step between the references (the template), whereas
a displaced or rotated container redistributes power among chains and
subbands differently. With $\Delta y_i$ the step of element $i$
of the sample against the interpolated first reference (Eq.~\ref{eq:aba}), $\Delta y_{12,i}$ that of the second reference, and $\Delta
y$, $\Delta y_{12}$ their element means, the residual
\begin{equation}
r = \Big[\frac{1}{|\mathcal I|}\sum_{i\in\mathcal I}\big(\Delta y_i-\hat\rho\,\Delta y_{12,i}\big)^2\Big]^{1/2}
\label{eq:saltfit}
\end{equation}
measures the part of the sample's change that conductivity cannot explain: each element should move $\hat\rho$ times as much as between the references. It is
first order in the displacement, needs no extra capture and is evaluated at 2.4~GHz, the reading band; \sys{} requests
repositioning if $r>1.16$~dB, the largest residual of a correctly seated capture
(\S\ref{sec:seaterr}).

\subsection{Error budget and screening}
\label{sec:budget}

\begin{table}[t]
  \caption{Failures request a repeat, not a misreading.}
  \label{tab:failures}
  \label{sec:failures}
  \small
  \setlength{\tabcolsep}{2.0pt}
  \begin{tabular}{@{}llll@{}}
    \toprule
    Failure & Test & Ref. & Action \\
    \midrule
    Low-power frame & ${<}$ median $-6$~dB & \S\ref{sec:artefacts} & drop frame \\
    Frame loss & ${>}50\%$ of frames & -- & repeat capture \\
    Seating changed & $m<0.93$ & Eq.~\ref{eq:gate} & reposition \\
    No coupling & $S<0.1$~dB/(g/L) & \S\ref{sec:factorsmain} & change container \\
    Sample displaced & $r>1.16$~dB & Eq.~\ref{eq:saltfit} & reposition \\
    Reference drift & $|y_r^+-y_r^-|>1.2$~dB & Eq.~\ref{eq:aba} & repeat sequence \\
    Undecided & $x_{\mathrm{th}}\in\hat x_u\pm2\delta\hat x_u$ & Eq.~\ref{eq:error} & add a cycle \\
    \bottomrule
  \end{tabular}
\end{table}

\textbf{An analytical budget bounds each estimate.} By linear error propagation, the estimate of Eq.~\ref{eq:twoanchor} has the
uncertainty
\begin{equation}
\delta\hat x_u = \sqrt{(1-\hat\rho)^2\delta x_1^2 + \hat\rho^2\delta x_2^2 + (\delta_{\mathrm n}/S)^2\big(1-\hat\rho+\hat\rho^2\big)},
\label{eq:error}
\end{equation}
with the references' TDS uncertainties $\delta x_1$ and $\delta x_2$, the step noise
$\delta_{\mathrm n}$ (\S\ref{sec:null}) and the sensitivity $S=|\Delta y_{12}|/(x_2-x_1)$ measured in place. Both steps share the first reference, so the variance factor $1-\hat\rho+\hat\rho^2$ is 0.75--1 between the references and grows outside them (App.~\ref{sec:tworefapp}). With one reference and a carried sensitivity (Eq.~\ref{eq:estimator}), the last two terms become $[\delta_{\mathrm n}^2+(\Delta y\,\delta S_f/S_f)^2]/S_f^2$, with $\delta S_f$ the error of the carried value. A reference--sample temperature difference adds a further term: 1$^\circ$C is equivalent to about 0.45~g/L at 2.4~GHz and low TDS (App.~\ref{sec:temperature}), so \sys{} measures all containers at the same temperature. The reading uses
2.4~GHz, where $\kappa$ varies least between placements and the ionic share of
$\varepsilon''$ is largest (46\% at 5~g/L and 25$^\circ$C, against 17\% at
5~GHz).

\textbf{The budget decides each limit.} For a threshold $x_{\mathrm{th}}$, such as a rise above a source's baseline~\cite{epacond} or an established class limit (1, 3 and 10~g/L for saline water~\cite{usgssaline}, 5 and 7~g/L for livestock~\cite{nrclivestock}), \sys{} reports \emph{above} if
$\hat x_u - 2\delta\hat x_u > x_{\mathrm{th}}$, \emph{below} if
$\hat x_u + 2\delta\hat x_u < x_{\mathrm{th}}$, and requests a repeat
otherwise; under Gaussian errors, $\pm2\delta\hat x_u$ is an approximate 95\%
interval.

\textbf{Repeated placements narrow the interval.} Seating varies only between placements (\S\ref{sec:null}): the user alternates the containers (reference, sample, \ldots, reference), and \sys{} averages the $n$ steps, each against the interpolated reference (Eq.~\ref{eq:integrate}, App.~\ref{sec:integrateapp}), adding cycles until the interval of Eq.~\ref{eq:error} excludes the threshold, in place of a \emph{repeat}.

\section{Implementation}
\label{sec:implementation}

\begin{figure}[t]
  \centering
  \includegraphics[width=\columnwidth]{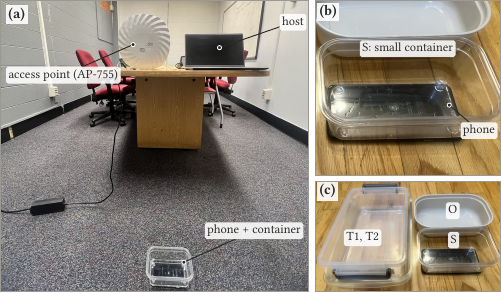}
  \caption{\textbf{Setup.} (a)~M1, AP at 1~m; (b)~phone, container S; (c)~containers T1, T2 (stacked), O (opaque), S.}
  \label{fig:setup}
\end{figure}

The prototype (Fig.~\ref{fig:setup}) consists of two COTS access points, a rooted Pixel~5 that runs the reading app, three unmodified phones (\S\ref{sec:stock})
and a host running Algorithm~\ref{alg:swap}.

\label{sec:acquisition}
\textbf{The access point exports per-frame CSI.} Both are enterprise tri-band access points
(HPE Aruba Networking \mbox{AP-755})~\cite{ap755} whose 2.4 and 5~GHz radios each report four receive chains. Experimental firmware provided by HPE Aruba Networking exports, at up to 1~kHz, $h_{\ell,q}(k)$ on every subcarrier $k$ of every receive chain $q$ for each frame $\ell$ from a selected client, with the chain's $\mathrm{RSSI}_{\ell,q}$, to a host over Ethernet. The
Pixel~5 transmits 20~MHz frames at 2.4~GHz (52 subcarriers) and 80~MHz frames
at 5~GHz (208 subcarriers). \sys{} samples the phone at 30 reports per second (about 28 arrive),
sufficient for a liquid at rest, and uses only per-chain CSI and RSSI,
as open CSI tools report~\cite{csitool,picoscenes} and IEEE 802.11bf standardises~\cite{ieee80211bf}.

\textbf{Readings use channel~11,} the 2.4~GHz home channel. Most captures were recorded as 11-channel hops (App.~\ref{sec:hopcap}); those of \S\ref{sec:handling} and the home-channel phone captures of \S\ref{sec:stock} used channel~11 alone. The 5~GHz radio records 30~s on its 80~MHz channel for the signature check.

\textbf{Hopping captures hold the transmit power.} Because the captures of \S\ref{sec:block} and \S\ref{sec:three} hop across channels, the app holds the Pixel~5's transmit power at 12~dBm (hold mode, \S\ref{sec:stock}) except in the own-power and report-mode captures (\S\ref{sec:stock}, App.~\ref{sec:reportmode}).

\section{Evaluation}
\label{sec:eval}

\subsection{Methodology}
\label{sec:method}

\begin{table}[t]
  \caption{Datasets (Pixel~5, AP-755, sea salt unless noted); CSI: seconds recorded; robustness: Table~\ref{tab:datarob}a.}
  \label{tab:data}
  \footnotesize
  \setlength{\tabcolsep}{4pt}
  \begin{tabular}{@{}l l c l r@{}}
    \toprule
    Dataset & Site & TDS (g/L) & Varied & CSI (s) \\
    \midrule
    Three rooms    & M1, O2, L3 & 0.28--9.0 & room, filling         & 5782 \\
    Natural water  & O2         & 0.20--32  & water source          & 968 \\
    \midrule
    Placements     & Lab, home  & 0.13--6.9 & placement, TDS        & -- \\
    Null block     & Lab        & 0.27      & repositioning         & 792 \\
    \bottomrule
  \end{tabular}
\end{table}

\textbf{Setup.} Table~\ref{tab:data} summarises the datasets, recorded in the lab, a home, an office and a meeting room: beyond the development data, 417 captures and 6.9~h of CSI (about 24{,}900 one-second windows) on 2.4~GHz channel~11 and 5~GHz channel~36 (\S\ref{sec:implementation}). Except for the natural waters of \S\ref{sec:natural}, the liquids are tap water (0.13--0.27~g/L) with added natural sea salt, so every reference and sample has approximately the ionic composition of seawater, as in the saline intrusion of \S\ref{sec:intro}; they are held in a 300 or 500~ml food container on the phone or, 250~ml each, in the identical containers of App.~\ref{sec:swap}. A handheld TDS, conductivity and temperature meter (0--9.99~g/L, $\pm2\%$, factory calibrated) provides the ground truth; solutions reached room temperature in a temperature-controlled room. Each state is captured for 10--60~s per band (88~s with hopping), referenced to the empty phone or container in the placement study and to the reference solution in the blocks. We will release the per-packet CSI and RSSI, metadata, ground truth and the code that reproduces every number in this section, without the access-point firmware.

\textbf{Development and test data.} The design was fixed on development data: the placement study, the
in-place TDS increments and the pilot block (App.~\ref{sec:dev}) set the reading band, the container
requirements and the signature threshold, and the null block (\S\ref{sec:null}) set $\delta_{\mathrm n}$ and the drift limit. The readings of \S\ref{sec:accuracy} at M1, O2 and L3 were
taken afterwards, at placements not used for development. Two choices also use them; neither determines the principal results. (i)~The residual threshold of 1.16~dB is the largest residual of a correctly seated capture, including the M1 and L3 samples (\S\ref{sec:seaterr}); the threshold frozen on development data alone, 0.97~dB (the null-block repositionings and the correctly seated sample of \S\ref{sec:seaterr}), rejects the same 83\% of harmful misplacements, but 60\% of harmless ones against 20\%. (ii)~Channel~11, the home channel, was configured before any test capture (\S\ref{sec:acquisition}), but reading it alone rather than the median over the hop was decided on the test captures; chosen on any two of the three placements it is channel~11 every time (App.~\ref{sec:channels}), and in the null block it has the second-lowest step noise of the 11 channels. \S\ref{sec:accuracy} and Table~\ref{tab:ablation} therefore also report the configuration frozen on development data alone (median over the hop). The within-placement regressor control (\S\ref{sec:identifiability}) also uses the M1 readings.

\textbf{Metrics.} We report the signed error of each estimate against the meter, its mean absolute error
(MAE) and its maximum, in g/L of TDS (1~g/L corresponds to 2.1~mS/cm for these solutions), and the screening
decisions at the class limits of 1, 3, 5, 7 and 10~g/L: correct, incorrect or a requested repeat; a \emph{sample--limit pair} is the decision for one sample at one limit. The first reference is the low one ($x_1<x_2$). M1, O2 and L3 are a meeting room, an office and a living room, with the AP 1, 2 and 3~m away.

\textbf{Baselines.} A single reading against the empty phone (\S\ref{sec:identifiability}); one reference
with the sensitivity transferred from the in-place increments (Eq.~\ref{eq:estimator}) or frozen at the median
of the other placements; a random forest reading the absolute channel-11 element levels (24) of one capture, with no reference or empty-phone capture, trained on every capture of known TDS at the
other two of M1, O2 and L3, and their mean TDS, scored on the samples; the 11-channel hop median instead of channel~11;
and the phone's power control instead of held power.

\subsection{End-to-end accuracy}
\label{sec:accuracy}

\begin{figure*}[t]
  \centering
  \includegraphics[width=\textwidth]{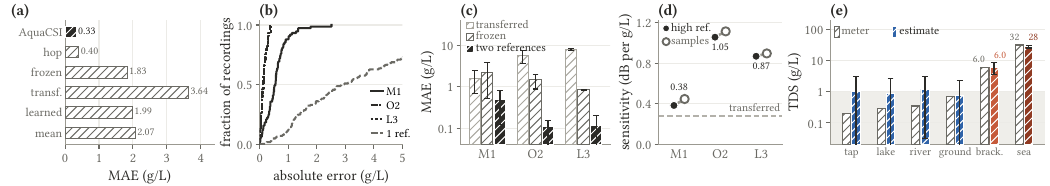}
  \caption{\textbf{End-to-end accuracy.} (a)~MAE per method over M1, O2 and L3; (b)~CDF of the absolute error per $W=22$ recording (1~ref.: transferred); (c)~MAE and (d)~sensitivity at M1, O2 and L3; (e)~natural waters, non-negative estimate (App.~\ref{sec:nonneg}; 95\% interval; red: flagged; shaded: freshwater).}
  \label{fig:accuracy}
\end{figure*}

\begin{table}[t]
  \caption{Ablation over the three rooms (g/L); screening: \% of sample--limit pairs; baselines: \S\ref{sec:method}. Dev.: development-frozen.}
  \label{tab:ablation}
  \centering\small
  \setlength{\tabcolsep}{2.2pt}
  \begin{tabular}{@{}l cccc c ccc@{}}
    \toprule
    & \multicolumn{4}{c}{MAE} & & \multicolumn{3}{c}{Screening} \\
    \cmidrule(lr){2-5}\cmidrule(l){7-9}
    Method & All & M1 & O2 & L3 & max & corr. & rep. & incorr. \\
    \midrule
    \textbf{\sys{}} & \textbf{0.33} & \textbf{0.50} & \textbf{0.11} & \textbf{0.11} & 1.44 & 73 & 27 & \textbf{0} \\
    Hop (dev.) & 0.40 & 0.48 & 0.29 & 0.36 & 0.96 & 72 & 28 & 0 \\
    1 ref., frozen & 1.83 & 2.24 & 1.46 & 0.87 & 4.75 & 46 & 46 & 8 \\
    1 ref., transf. & 3.64 & 1.61 & 5.59 & 7.93 & 8.60 & 35 & 61 & 4 \\
    Learned & 1.99 & 2.65 & 1.46 & 0.28 & 5.74 & -- & -- & -- \\
    Mean TDS & 2.07 & 2.48 & 1.79 & 0.82 & 5.41 & -- & -- & -- \\
    \bottomrule
  \end{tabular}
\end{table}

\textbf{Across the three rooms, \sys{} reads with a mean absolute error of 0.33~g/L (0.69~mS/cm) and no incorrect decision.} Over every reading of 1.0--7.5~g/L at M1, O2 and L3, the maximum error is 1.44~g/L and the bias $+0.11$~g/L; per room, the error is 0.50~g/L at M1, 0.11~g/L at O2 and 0.11~g/L at L3 (Fig.~\ref{fig:accuracy}, Table~\ref{tab:ablation}). From one reading, \sys{} decides 73\% of the sample--limit pairs, all correctly. At $\pm2\delta\hat x_u$ the decided pairs lie mostly away from limits: of those within 1~g/L of a limit, 22\% are decided. The budget is conservative: narrowing the interval to $\pm\delta\hat x_u$ raises the decided pairs to 87\%, and those near a limit to 55\%, still without an incorrect decision (first at $\pm0.75\delta\hat x_u$). Further cycles resolve the repeats (\S\ref{sec:block}). Frozen on development data (median over the hop), \sys{} reads with 0.40~g/L, again without an incorrect decision. We collected 2{,}148 recordings of $W=22$ reports (0.8~s) over the 11 channels; those of channel~11, which \sys{} reads, err by 0.38~g/L (M1 0.57, O2 0.14, L3 0.15), 93\% within 1~g/L (Fig.~\ref{fig:accuracy}b), and those of $W=112$ (4.1~s) by 0.32~g/L (Fig.~\ref{fig:blockapp}e).

\textbf{Without the second reference, the error grows at every placement.} A sensitivity transferred from the in-place increments errs most at L3, whose coupling is three times the transferred one and whose samples lie farthest from the low reference, and one frozen at the other placements errs most at M1, whose coupling is less than half of theirs (Table~\ref{tab:ablation}); a carried sensitivity biases the estimate without widening its interval, so fewer pairs are decided, some incorrectly; a regressor trained at the other two placements errs by 1.99~g/L, close to the mean TDS (2.07~g/L) (\S\ref{sec:identifiability}).

\subsubsection{Samples across the range in repeated sessions}
\label{sec:block}

\begin{figure}[t]
  \centering
  \includegraphics[width=\columnwidth]{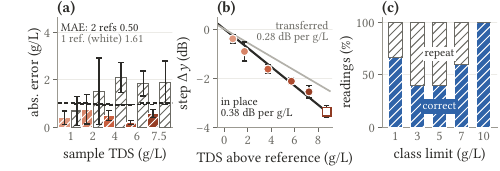}
  \caption{\textbf{M1, three sessions.} (a)~MAE (white: one reference; dashes: budget); (b)~step vs TDS (square: high ref.); (c)~screening, none incorrect.}
  \label{fig:block}
\end{figure}

We measured samples across the screening range at M1, where no parameter is fitted to the room: identical 250~ml containers hold the reference, a second reference and sea-salt samples of 1.0--7.5~g/L (2.1--16~mS/cm), each filled and measured in three independent sessions (Fig.~\ref{fig:blockapp}a) over 116~min and read on channel~11 (Eq.~\ref{eq:aba}, Eq.~\ref{eq:twoanchor}); we report every reading.

\textbf{Samples across the range are estimated with a mean absolute error of 0.50~g/L (1.1~mS/cm).} Averaged over the sessions, every sample is estimated
within 0.61~g/L (per-sample MAE ${\le}0.76$~g/L; Fig.~\ref{fig:block}a), and the measured position between the
references follows the meter closely (Fig.~\ref{fig:block}b), so the two-point calibration of
Eq.~\ref{eq:twoanchor} holds over the measured range. M1 departs from the protocol in two ways. First, each session measures the low reference once, after its first sample, so readings up to 73~min later carry drift that bracketing would remove. The effect is small: readings more than 37~min after the reference err by 0.52~g/L, against 0.46~g/L for the earlier ones (signed errors fall by about 1~g/L per hour, correlation $-0.64$). Second, all sessions use the high-reference capture of session~1, as O2 and L3 use one per placement; read against their own high-reference captures, the sessions err by 0.52~g/L: the coupling holds across sessions.

\textbf{All screening decisions are correct.} With the interval $\pm2\delta\hat x_u$ of
Eq.~\ref{eq:error}, the decision rule of \S\ref{sec:reading} decides 61\% of
the M1 sample--limit pairs, all correctly, and requests a repeat for
the rest, where the interval includes the limit (Fig.~\ref{fig:block}c). The interval uses a step noise of 0.42~dB, as no reference capture follows these samples (\S\ref{sec:null}), and a reference TDS uncertainty of 3\%, the meter's $\pm2\%$ with a margin for preparation.

\textbf{Further cycles resolve repeats, and the errors are within the budget.} Treating the sessions of each sample as cycles of Eq.~\ref{eq:integrate}, the stopping rule decides 80\% of the sample--limit pairs within three cycles, all correctly. Nearly every error falls within one standard deviation (median 0.39~s.d.), more than the 68\% a calibrated budget predicts: the null-block noise overstates that observed at M1 (0.42 against 0.24~dB), so the intervals are conservative. With the observed scatter instead (for comparison only), the repeats fall by 45\%, still without an incorrect decision.

\subsubsection{Three placements}
\label{sec:three}

The coupling differs most between placements, so O2 and L3 test its measurement with the references of \S\ref{sec:block} in repeated sessions, at 1.5--3.0~g/L and 3.5--4.2~g/L, part of the 2{,}148 recordings of \S\ref{sec:accuracy}; M1 covers the range.

\textbf{The second reference reads both rooms accurately.} Without any parameter fitted to the room, the O2 readings err by 0.11~g/L (at most 0.27~g/L) and the L3 readings by 0.11~g/L (Fig.~\ref{fig:accuracy}c); from one reading, \sys{} decides 87\% of the sample--limit pairs in each room, all correctly.

\textbf{The coupling differs by a factor of almost three between placements, so one reference
does not transfer.} The high reference implies a sensitivity of 0.38~dB per g/L at M1, 1.05 at
O2 and 0.87 at L3, and the samples agree (Fig.~\ref{fig:accuracy}d). The coupling, the mean of the element couplings (Eq.~\ref{eq:element}), depends on the room because each AP chain receives a room-dependent mixture of the phone's two antennas, which absorb differently. At O2 and L3, $\kappa\approx0.68$ and 0.56 exceed the largest simulated chain coupling (0.39, App.~\ref{sec:fdtd}), a sign that the ions there also alter the pattern, which the second reference measures in place.

\subsubsection{Natural water samples}
\label{sec:natural}

Natural waters (tap, lake, river and ground water, brackish water, and seawater diluted by a known ratio to the meter's range) were read at O2 against references of 0.20 and 5.0~g/L (App.~\ref{sec:nonneg}), without the seating checks.

\textbf{Brackish water and seawater are flagged.} Their estimates
err by $+0.04$ and $-3.7$~g/L, 1\% and 12\% of the meter value, and the screening rule of \S\ref{sec:reading} places both above the freshwater limit of 1~g/L~\cite{usgssaline}. The references, read in a session two days after those of \S\ref{sec:three} with the phone at a different position, imply a sensitivity of 0.25~dB per g/L (1.05 there): the coupling follows the placement and is measured anew in each reading. They pass
the coupling test of Table~\ref{tab:failures}; the step stays close to linear
in TDS up to seawater (32~g/L by dilution), saturating slightly.

\textbf{Freshwater samples require further cycles.} The freshwater samples lie within 0.50~g/L of the low reference, a step below the between-capture noise; reporting the mean of each reading's distribution restricted to non-negative values (App.~\ref{sec:nonneg}) reduces their mean error from 0.87 to 0.58~g/L (Fig.~\ref{fig:accuracy}e). For these, the screening rule requests further cycles (Eq.~\ref{eq:integrate}), so no decision is incorrect.

\subsection{Phones at their own transmit power}
\label{sec:stock}

\begin{figure}[t]
  \centering
  \includegraphics[width=\columnwidth]{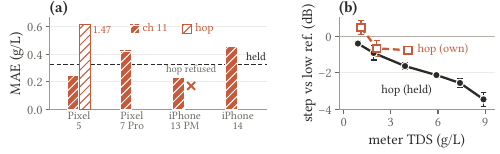}
  \caption{\textbf{Phones at own power.} (a)~MAE, channel~11 alone and in the hop ($\times$: refused; PM: Pro Max; dashed: Pixel~5 held, three rooms); (b)~Pixel~5 step from the low reference vs TDS under the hop, power held (black) and own (red).}
  \label{fig:stock}
\end{figure}

A level measurement requires constant transmit power over one reading (Eq.~\ref{eq:links}).

\textbf{On the home channel, the phones need no power control.} At their own transmit power (the Pixel~5 with its cap lifted, the others unmodified), against references of 0.20 and 7.0~g/L on channel~11, all four phones clear the coupling test and read with a mean absolute error of 0.34~g/L (Table~\ref{tab:phones}, Fig.~\ref{fig:stock}a), comparable to the Pixel~5 with its power held, including the two whose power control responds to the water under hopping.

\begin{table}[t]
  \caption{Own power, channel~11 alone and in the hop (brackets: Pixel~5 held, M1 subset; --: not run).}
  \label{tab:phones}
  \centering\footnotesize
  \setlength{\tabcolsep}{2.2pt}
  \begin{tabular}{@{}l cccc@{}}
    \toprule
    & Pixel~5 & Pixel~7~Pro & iPhone~13 Pro Max & iPhone~14 \\
    \midrule
    S (dB per g/L) & 0.51 & 0.83 & 0.38 & 0.58 \\
    MAE (g/L) & 0.25 & 0.42 & 0.23 & 0.45 \\
    \midrule
    MAE, ch.~11 in hop & 1.47 (0.56) & -- & refused & -- \\
    \bottomrule
  \end{tabular}
\end{table}

\textbf{Under channel switches, the power control responds to the water.} Across the switches of the hop, the Pixel~5's own power is stable while the water is unchanged (App.~\ref{sec:ownpower}) but changes with the solution (Fig.~\ref{fig:stock}b), and its samples err by 1.47~g/L, against 0.56~g/L held (Fig.~\ref{fig:stock}a, Fig.~\ref{fig:stockapp}a); the iPhone~13 Pro Max's power control offsets most of the absorption, and the coupling test of Table~\ref{tab:failures} refuses its reading rather than misreading it (App.~\ref{sec:hopapp}). After each switch the power control settles anew with the water present, so under switches the app holds the power.

\subsection{Robustness to how the containers are handled}
\label{sec:handling}

A reading assumes identical containers, equally filled, seated alike and at one temperature. We violate each in turn.

\subsubsection{Seating errors and the conductivity-consistency check}
\label{sec:seaterr}

\begin{figure*}[t]
  \centering
  \includegraphics[width=\textwidth]{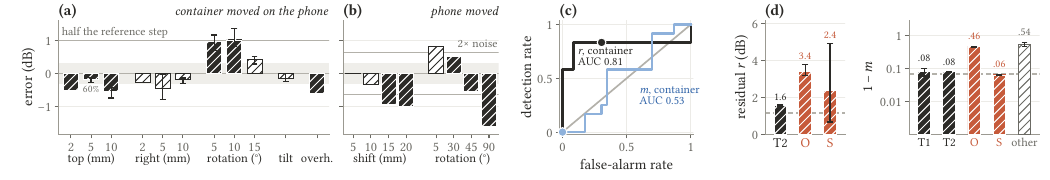}
  \caption{\textbf{Seating checks.} (a)~Container and (b)~phone moves, O2 (filled: rejected; \%: share rejected); (c)~ROC, harmful misplacements (dot: threshold); (d)~residual $r$ and signature change $1-m$ per container type; dashed: thresholds.}
  \label{fig:seaterr}
\end{figure*}

To test the seating checks, containers of 3.7~g/L were placed at O2 with deliberate errors: shifts of 2--10~mm toward the top and right edge of the phone, rotations of 5--15$^\circ$, a 1~mm tilt and a 10~mm overhang (App.~\ref{sec:phonemove}). The error of a misplacement is its 2.4~GHz level minus that of the correct seating, corrected for reference drift (Eq.~\ref{eq:aba}).

\textbf{A rotation shifts the level by half the reference step.} Rotations by 5
and 10$^\circ$ raise the level by about half the step between the references, so the TDS is underestimated, and 15$^\circ$ by less; shifts of 2--10~mm and the overhang lower it by 10--30\% of that step, and the
1~mm tilt by less. Repeating a misplacement reproduces its level within the repositioning noise (Fig.~\ref{fig:seaterr}a): the effects are systematic, as a nominally round container is not symmetric
in the near field.

\textbf{Container misplacements require a second check.} Every
misplacement passes the threshold of Eq.~\ref{eq:gate} against the first reference, and $m$ separates the harmful ones, which
move the level by more than 0.63~dB, twice the null-block noise on channel~11
(\S\ref{sec:null}), from the others no better than chance (area under the ROC
curve 0.53; Fig.~\ref{fig:seaterr}c): correctly seated captures vary over the same range (Table~\ref{tab:seatchecks}b), as expected of a score second order in a small change (App.~\ref{sec:phonemove}).

\textbf{The conductivity-consistency check rejects 83\% of harmful misplacements.} No correctly seated capture (the consecutive null-block repositionings, the channel-11 samples at M1 and L3 and the correctly seated captures here) has a residual $r$ (Eq.~\ref{eq:saltfit}) above 1.16~dB. At this threshold, $r$ rejects 83\% of the harmful
misplacements and 20\% of the harmless ones, which
move the level by less than 0.32~dB (area under the ROC curve 0.81; Fig.~\ref{fig:seaterr}c). It rejects 75\% of
the rotations, for which $r$ grows with the error (rank correlation 0.93),
and 39\% of the shifts; the harmful misplacements that pass both checks are 5~mm lateral shifts (0.67 and 0.80~dB, about 3~g/L here), which the keyed mark of \S\ref{sec:overview} would exclude. Of the CSI statistics evaluated (Table~\ref{tab:seatchecks}b), $r$ at
2.4~GHz rejects the most harmful misplacements with the fewest harmless ones. Chosen on the repeated misplacements alone, it
separates the original ones with an area under the ROC curve of 1.0.

\textbf{The spatial signature detects a moved phone.} A moved phone carries its antennas to another point of the room's field, and $1-m$ grows over tenfold from the smallest to the largest move: the signature check rejects every shift of 15~mm or more and every rotation of 30$^\circ$ or more, and the conductivity-consistency check rejects the 5$^\circ$ rotation that passes it, so the checks reject every phone move that changes the level by more than twice the noise (Fig.~\ref{fig:seaterr}b, App.~\ref{sec:phonemove}).

\subsubsection{Fill volume, container type and temperature}
\label{sec:factorsmain}

\begin{figure}[t]
  \centering
  \includegraphics[width=\columnwidth]{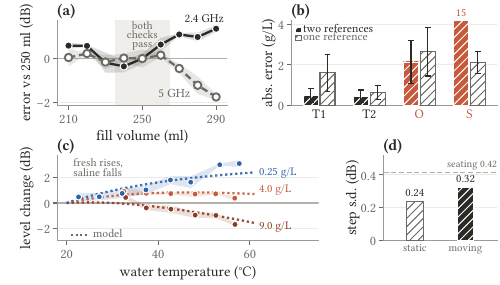}
  \caption{\textbf{Handling.} (a)~Fill volume; (b)~container (white: one reference); (c)~level change from 20~$^\circ$C vs water temperature; (d)~s.d.\ at rest (dashed: seating).}
  \label{fig:factors}
\end{figure}

\textbf{Equal volumes are required to within 2~ml.} Near the protocol's 250~ml, the 2.4~GHz level changes by about 0.05~dB per ml; a fill line read to within $\pm2$~ml contributes about 0.1~dB, a third of the between-capture noise, and the checks reject volume errors of 20~ml or more (Fig.~\ref{fig:factors}a, App.~\ref{sec:volume}).

\textbf{A transparent container that covers the phone performs like the standard one.} A transparent container of another make reads with a mean absolute error of 0.46~g/L, against 0.50~g/L for the standard one at M1: the second reference absorbs its 20\% lower sensitivity as it absorbs placement differences. An opaque container absorbs, and both checks reject its readings; a small one that covers only part of the phone does not couple, and the coupling test refuses it. Thresholds are set per container type (Figs.~\ref{fig:seaterr}d and~\ref{fig:factors}b, App.~\ref{sec:containers}).

\textbf{A common temperature cancels the Debye background.} Warming the water from 20 to 60~$^\circ$C raises the level of the 0.25~g/L reference by 2.3~dB and lowers that of the 9.0~g/L reference by 2.2~dB, the signs Eq.~\ref{eq:debye} predicts; one coupling, 2.4 times the ionic one, describes both, so temperature also acts beyond $\varepsilon''$. At a common temperature, the step of Eq.~\ref{eq:step} retains only the ionic term (Fig.~\ref{fig:factors}c, App.~\ref{sec:temperature}).

\subsection{Robustness to the environment}
\label{sec:environment}

\textbf{People and traffic add less than the seating noise.} With the low reference at rest at O2 for 75~min, consecutive captures differ by 0.32~dB (s.d.) while a person moves in the room, against 0.24~dB without movement: movement adds at most 0.22~dB in quadrature, less than the seating noise (Fig.~\ref{fig:factors}d, App.~\ref{sec:integration}). Background traffic of 10~Mb/s from a second client changes the level no more than successive captures do, and near-saturating traffic between reference and sample adds $\le$0.37~dB (App.~\ref{sec:traffic}).

\subsection{Design choices}
\label{sec:choices}

\textbf{A single channel is as accurate as the median over the hop.} On the hop captures of \S\ref{sec:block} and \S\ref{sec:three}, channel~11 errs by less than the hop median in 74\% of the readings (0.33 against 0.40~g/L; two-sided sign test, $p = 0.02$, on the same readings that selected channel~11, \S\ref{sec:method}), and neither makes an incorrect screening decision (Fig.~\ref{fig:stockapp}b, Table~\ref{tab:ablation}).

\textbf{Longer captures reach a noise plateau.} With the reference at rest, without reseating (\S\ref{sec:environment}), the step noise falls from 0.31~dB with 2.5-min blocks to 0.10~dB with 5-min blocks, and no further with longer ones. In this series, whose power hold restarts with every capture, consecutive captures alternate in level (97\% of steps change sign) with a phase that changes during the series, consistent with a change of the phone's transmit configuration (App.~\ref{sec:csdapp}); the null block, reseated, does not alternate (29\%). Such a change can bias the step of one cycle; the end-to-end readings, recorded the same way, include it, and repeated cycles average it out. At the class limits of 3--10~g/L, about 4~s of channel-11 reports per capture suffice (App.~\ref{sec:inttime}), as the $W=112$ recordings of \S\ref{sec:accuracy} confirm.

\section{Discussion}
\label{sec:discussion}

\textbf{The accuracy suffices for early warning.} The saline events of \S\ref{sec:intro} raise TDS by a gram per litre or more. A handheld meter ($\pm2\%$) is more accurate; \sys{} serves where a CSI-capable access point and a phone are present but no meter is, at the cost of two references, matched containers and a common temperature. One reading resolves about $\delta_{\mathrm n}/S$ (1~s.d.; 1.1, 0.4 and 0.5~g/L at M1, O2 and L3), known from the reference step before any sample, so the app can suggest moving the access point or phone. A high reference 10\% off, not 3\%, biases a mid-range estimate by $\hat\rho\,\delta x_2\approx0.5$~g/L, so references are prepared by mass.

\textbf{Each error term has a remedy:} repeated readings average the step noise (Eq.~\ref{eq:integrate}) and bracketing references bound the sensitivity term. A weighed addition of sea salt to the sample in place measures the coupling without reseating (App.~\ref{sec:steps}) and could replace the second reference container.

\textbf{Limitations.} The CSI export relies
on unreleased vendor firmware. Report mode and untrained users remain to be evaluated. Natural waters were read indoors, not at the source; inland waters salinised by irrigation or evaporation
differ in composition from the seawater-based samples, changing the conductivity-to-TDS factor, and class decisions use the meter's TDS, not gravimetric TDS.
Resolving freshwater from the 1~g/L limit takes further cycles
(\S\ref{sec:natural}), and a 5~mm lateral container shift passes both seating checks
(\S\ref{sec:seaterr}), which a keyed mark, not yet built, would exclude; fill errors of 3--19~ml also pass both checks. The 5~GHz check was not run at the phones' own power.
\sys{} screens only for ionic contamination.

\section{Related work}
\label{sec:related}

\textbf{RF liquid sensing is mostly classification.} WiMi~\cite{wimi}
identifies ten liquids with commodity Wi-Fi, TagScan~\cite{tagscan} ten with RFID, RF-EATS~\cite{rfeats} food and liquids, and LiquID~\cite{liquid} 33 liquids from permittivity with ultra-wideband radios; millimetre wave distinguishes liquors 1\% apart in alcohol~\cite{fgliquid}, and Wi-Fi identifies liquids in arbitrarily placed containers~\cite{liquimager}. All discriminate among trained alternatives; Wi-Fi also senses liquid level~\cite{liquidsense}, volume~\cite{wangbaggage}, saline water~\cite{limaterial} and, with ESP32 boards, lead-contaminated water~\cite{maghdid}.
WiEps~\cite{wieps}, to our knowledge the only commodity Wi-Fi estimate of a liquid's dielectric properties, inverts CSI through a liquid between the antennas to permittivity and conductivity (errors 4.0\% and 8.9\%), calibrated on ethanol--water; Strobe~\cite{strobe} measures soil moisture and conductivity to a buried receiver. Both sense propagation at a fixed geometry, which \sys{} removes with a reference.

\textbf{Dedicated sensors define the accuracy benchmark.} Resonant
cavities~\cite{gennarelli}, split-ring resonators~\cite{velez}, a passive RFID label ($\pm$0.05~S/m)~\cite{makarovaite} and resonant salinity sensors ($<$0.1~psu)~\cite{miSSo} need a sample cell or dedicated hardware; a commodity touchscreen senses conductivity in contact~\cite{horstmann}.

\textbf{\sys{} needs neither client-side CSI nor path separation.} Client-side CSI tools~\cite{csitool,nexmon,picoscenes} require control of the sensing device. Angle and delay estimators~\cite{arraytrack,phaser,spotfi,chronos,mdtrack} separate paths metres apart, whereas the water on a phone is a loss that scales all paths nearly equally (App.~\ref{sec:features}).

\section{Conclusion}

Near-field absorption makes the ions in water observable to a commodity Wi-Fi link, but the water also reshapes the radiation pattern, so no single reading identifies the TDS at an unseen placement. Two reference solutions on the same mark cancel the pattern and measure the coupling in place; seating checks and an error budget govern each decision. Without per-room training, \sys{} reads samples across the screening range in three rooms and repeated sessions with a mean absolute error of 0.33~g/L and no incorrect decision, and it flags natural brackish water and seawater. Because device properties enter only through terms the references cancel or measure, the same procedure holds across rooms whose coupling differs almost threefold, across container makes, and across four smartphones of two makers at their own transmit power (0.34~g/L).

The access point measures the phone's acknowledgements on its home channel, so the sensing can ship as an access-point firmware feature and the phone side as an ordinary app, with no CSI or IEEE~802.11bf~\cite{ieee80211bf} support on the phone; matched containers and reference solutions, which a meter's calibration also needs, are the only further requirements. More broadly, a reference measured in place can replace the fixture on which radio-frequency liquid sensing has relied, wherever a property changes mainly a sample's dielectric loss in the near field of a commodity radio. Deployed Wi-Fi infrastructure can thus screen for ionic contamination where saline intrusion advances and no meter is available.

\begin{acks}
We thank HPE Aruba Networking for access to the experimental AP-755 CSI firmware.
\end{acks}

\bibliographystyle{ACM-Reference-Format}
\bibliography{refs}

\appendix

\section{Near-field model and simulation}
\label{sec:nearfield}

{\looseness=-1 \appsec{The near-field model fits}\label{sec:nfit} Against the empty phone, tap water and two saline solutions (0.13--6.86~g/L) lower the level by 2.4--5.8~dB at 2.4~GHz and 7.2--9.7~dB at 5~GHz, monotonically in the TDS. A weighted least-squares fit of Eq.~\ref{eq:nearfield} (placement s.d., floor 0.3~dB; $\varepsilon''$ from Eq.~\ref{eq:debye}) gives $\kappa_f=0.311$ and 0.478 per unit $\varepsilon''$ at 2.4 and 5~GHz, with residuals within the placement noise ($\chi^2\le1.4$ with one degree of freedom) and a leave-one-out error of up to 1.8~dB; the levels of the M1 block depart from a line by at most 0.17~dB, below the step noise (Fig.~\ref{fig:blockapp}a). Second-order effects of the water (detuning, pattern perturbation and the change of $\varepsilon'$) add $\delta\kappa_i=-(\partial a_i/\partial x)/(\partial\varepsilon''/\partial x)$ to first order, one reason $\kappa$ varies between placements (\S\ref{sec:three}). A transmission model, with the phone as a dipole below a layer whose plane-wave transmission splits the power between the line of sight to the AP and the room, leaves slopes several times smaller than measured even with layer depth, antenna height and line-of-sight share fitted (\S\ref{sec:mechanism}). Through the sample, $\alpha=\omega\varepsilon''/(2c\sqrt{\varepsilon'})$, whose ionic part $\sigma/(2\varepsilon_0c\sqrt{\varepsilon'})$ is 0.39~dB/cm per g/L, adds to the 2.7 and 12~dB/cm of pure water at 2.4 and 5~GHz (20~$^\circ$C); with the normal-incidence reflection $|(1-\sqrt\varepsilon)/(1+\sqrt\varepsilon)|^2$ (4.4~dB) at each air--water crossing, 3~cm of water attenuates by at least 17 and 44~dB (\S\ref{sec:physics}).\par}

\appsec{A full-wave simulation matches the 2.4~GHz coupling}\label{sec:fdtd} In the Meep finite-difference time-domain solver~\cite{meep}, a phone-sized body ($14.5\times7.0\times0.8$~cm, $\varepsilon=3$, conducting ground plane, current element at the top edge) lies beneath a 1~mm container floor and a 0.6~cm water layer with loss $\sigma_D=\omega\varepsilon''/\varepsilon'$. The coupling of the power radiated into the room, $\kappa_{\mathrm{sim}}=-\partial(10\log_{10}P_{\mathrm{rad}})/\partial\varepsilon''$, matches the fitted 2.4~GHz coupling from the geometry alone (0.29--0.30 into the room and toward the AP, against 0.311, \S\ref{sec:mechanism}). The match concerns the slope, not the absolute loss: the water layer itself lowers the simulated level by 10~dB, against 2.4~dB measured. It holds at this depth (at 1.05~cm the coupling falls about fourfold) and not at 5~GHz, where the simulation couples 0.03--0.19 against 0.478; the second reference measures the coupling in either case. The equally weighted element mean of Eq.~\ref{eq:paired} couples less (0.18--0.27), because the chains differ (0.08--0.39 per chain at 2.4~GHz). In simulation, a 3~mm spacer beneath the water raises the 2.4~GHz level by 6.7~dB, consistent with a reach of a fraction of a wavelength.

\section{Two antennas and observables}

\appsec{Two transmit antennas}\label{sec:csdapp} With the second antenna delayed by the cyclic shift $\tau_c$ (\S\ref{sec:artefacts}), AP chain $q$ receives $H_q=H_{q1}+H_{q2}\,e^{-j2\pi f_k\tau_c}$, whose power carries a ripple $2|H_{q1}H_{q2}|\cos(2\pi f_k\tau_c+\psi_q)$, with $\psi_q$ the phase between the two copies, of period $1/|\tau_c|=5$~MHz. An element of Eq.~\ref{eq:paired} spans half a period, so a change of transmit configuration shifts the element levels (the ripple is up to 18~dB deep) but largely cancels in their mean (\S\ref{sec:null}). \textbf{Separating the antennas} requires a delay resolution $1/B$ finer than each antenna's delay profile, so 80 rather than 20~MHz: a per-packet least-squares fit of $H_q$ on a delay basis per antenna spanning the delay spread, $H_{qb}(k)=\sum_{\tau\in\mathcal T}c_{qb}(\tau)e^{-j2\pi f_k\tau}$ ($b=1,2$), separates them with a small residual and gives the antenna ratio $\sum_k|H_{q2}(k)|^2/\sum_k|H_{q1}(k)|^2$ and the delay spread of Table~\ref{tab:features}; the ratio is independent of the transmit power.

{\looseness=-1 \appsec{Other observables}\label{sec:features} A contrast $y_i-y_j$ responds to TDS by $-(\kappa_i-\kappa_j)\,\partial\varepsilon''/\partial x$ and to a repositioning by $\Delta a_i-\Delta a_j$, both set by the unknown geometry; removing $\bar a$ would need the total radiated power, and resonators separate $\varepsilon'$ from $\varepsilon''$ by the shift and quality factor of a resonance~\cite{gennarelli,velez}, which a commodity radio does not observe. The ionic term is flat across a band up to the $1/f$ of Eq.~\ref{eq:dedx}, so hopping adds no ionic information. The ions scale the spatial covariance by a common factor, $\mathbf R\approx\eta\,\mathbf R^{G}$ ($\mathbf R^{G}$: the room's channel), leaving its principal eigenvector and $m$ unchanged; the power along a fixed signature carries the same $10\log_{10}\eta$ as band power, and a rotation appears as a loss of $20\log_{10}m$~dB, which the signature check uses (Eq.~\ref{eq:gate}).\par}

\section{Noise, link and integration}

\appsec{Null block}\label{sec:nullapp} We model capture $L$ as $y_L=\mu+d(t_L)+s_L$, with seating $s_L$ independent between placements (s.d.\ $\sigma_s$), smooth drift $d$ and packet noise averaged out. Against the interpolated reference of Eq.~\ref{eq:aba}, linear drift cancels and
\begin{equation}
\operatorname{var}\Delta y=\sigma_s^2\big[1+(1-\theta)^2+\theta^2\big],\qquad
\theta=\frac{t_u-t_r^-}{t_r^+-t_r^-},
\label{eq:nullvar}
\end{equation}
which is $\tfrac32\sigma_s^2=\delta_{\mathrm n}^2$ (Eq.~\ref{eq:error}) for a sample midway.

\appsec{Either link carries the water term}\label{sec:linkapp} On channel $f$, uplink and downlink receive
\begin{equation}
P^{\uparrow}(f) = P_{\mathrm{ph}}(t) + C^{\uparrow}(f) + y_{p,f},\qquad
P^{\downarrow}(f) = P_{\mathrm{AP}} + C^{\downarrow}(f) + y_{p,f},
\label{eq:links}
\end{equation}
with $C$ the antenna gains, path loss and power tables. The link is linear: stepping the AP's power over its range changes the phone's received power dB for dB and leaves the uplink unchanged.

\appsec{Level from RSSI}\label{sec:rssiapp} Each chain's CSI is rescaled per packet to its RSSI,
\begin{equation}
h_{q}(k) \leftarrow h_{q}(k)\sqrt{10^{\mathrm{RSSI}_q/10} \Big/ \tfrac{1}{K}\textstyle\sum_{k}|h_q(k)|^2};
\label{eq:agc}
\end{equation}
packet-to-packet fluctuation dithers the 1~dB quantiser, so the mean over packets and chains resolves fractions of a dB.

\appsec{Two references}\label{sec:tworefapp} Both steps of Eq.~\ref{eq:twoanchor} share the first reference (covariance $\sigma_s^2$ for consecutive steps, approximately so against an interpolated reference), so the noise term of Eq.~\ref{eq:error} is $(\delta_{\mathrm n}/S)\sqrt{1-\hat\rho+\hat\rho^2}$; since $\hat x_u=(1-\hat\rho)x_1+\hat\rho x_2$, the references' TDS errors enter weighted by $1-\hat\rho$ and $\hat\rho$. The noise term is 0.87--1 times the noise of one reference for samples between the references and grows outside them, so references that bracket the threshold suit screening.

\appsec{Repeated placements}\label{sec:integrateapp} With $n$ samples, each midway between $n+1$ shared references, Eq.~\ref{eq:nullvar} gives $\operatorname{var}\overline{\Delta y}=(2n-\tfrac12)\sigma_s^2/n^2$, hence
\begin{equation}
\overline{\Delta y} = \frac1n\sum_{j=1}^{n}\Delta y_j,\qquad
\delta_{\mathrm n}(n) = \delta_{\mathrm n}\sqrt{\frac{4n-1}{3n^2}},
\label{eq:integrate}
\end{equation}
0.56 of one reading at $n=4$. \sys{} adds cycles until the interval excludes the threshold or $n_{\max}$ is reached (a sequential rule, with overall error above that of one 95\% test).

\appsec{Hop captures}\label{sec:hopcap} IEEE 802.11 channel-switch announcements~\cite{ieee80211} move the AP's 2.4~GHz radio, and the phone with it, across channels 1--11 (3.4-s dwell per channel, two visits each); a reading uses the channel-11 visits, dropping the first ten reports of each, which leaves about 120 reports per capture: reports arrive during only part of each dwell.

\appsec{Natural water}\label{sec:nonneg} The natural waters were filled by mass and read at held power against the low reference interpolated between its captures (Eq.~\ref{eq:aba}), at room temperature. Near the low reference Eq.~\ref{eq:twoanchor} can give $\hat x_u<0$. Treating $\hat x_u$ as Gaussian (s.d.\ $s$) about the true, non-negative TDS, \sys{} reports the truncated mean
\begin{equation}
\tilde x_u = \hat x_u + s\,\frac{\phi(\hat x_u/s)}{\Phi(\hat x_u/s)},\qquad
s = \frac{|x_2 - x_1|\,\delta_{\mathrm n}}{|\Delta y_{12}|},
\label{eq:nonneg}
\end{equation}
($\phi$, $\Phi$: standard normal density and distribution), which alters only readings within about $s$ of zero (\S\ref{sec:natural}).

\section{Further results and robustness}
\label{sec:blockapp}\label{sec:robustapp}

\begin{figure*}[t]
  \centering
  \includegraphics[width=\textwidth]{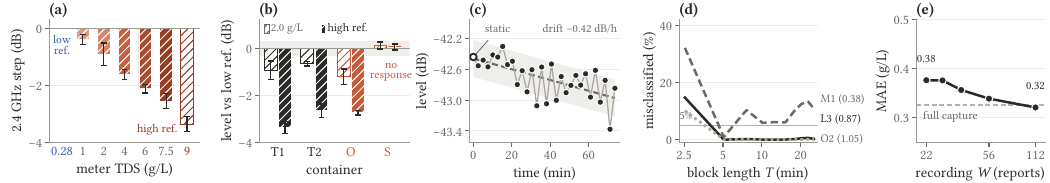}
  \caption{\textbf{Further results.} (a)~M1 step per sample, mean $\pm$ s.d.\ over sessions; (b)~level per container (white: 2.0~g/L, filled: high ref.; band: seating noise); (c)~reference at rest, a person moving (hollow: no movement; dashed: drift; band: $\pm$1~s.d.\ still); (d)~0.25/1.0~g/L confusion per placement (sensitivity, dB per g/L); (e)~channel-11 MAE against recording length $W$ (dashed: full capture).}
  \label{fig:blockapp}\label{fig:factorsapp}
\end{figure*}

\begin{table}[t]
  \caption{(a)~Robustness data (O2; container: M1; phones: site varied); (b)~rejected harmful/harmless moves (\%) at the largest value of a correctly seated capture (100/100, 0/0: all, none). $^\dagger$Both bands.}
  \label{tab:datarob}\label{tab:seatchecks}
  \scriptsize
  \setlength{\tabcolsep}{1.6pt}
  \begin{tabular}[t]{@{}l c l r@{}}
    \toprule
    \multicolumn{4}{@{}l}{(a)} \\
    Dataset & g/L & Varied & CSI (s) \\
    \midrule
    Seating     & 0.37--9.0 & misplaced    & 1209 \\
    Volume      & 3.1       & 210--290~ml  & 669 \\
    Temp.       & 0.25--9.0 & 20--60~$^\circ$C & 8411 \\
    Container   & 0.37--9.0 & type         & 660 \\
    Phones      & 0.20--9.0 & 4, power     & 3634 \\
    Traffic     & 9.0       & 0--50~Mb/s   & 880 \\
    Movement    & 0.4       & person       & 2640 \\
    \bottomrule
  \end{tabular}\hfill
  \begin{tabular}[t]{@{}l cc cc@{}}
    \toprule
    (b) & \multicolumn{2}{c}{2.4~GHz} & \multicolumn{2}{c}{5~GHz} \\
    \cmidrule(lr){2-3}\cmidrule(l){4-5}
    Check & AUC & Rej. & AUC & Rej. \\
    \midrule
    Signature $1-m$      & 0.48 & 100/100 & 0.53 & 0/0 \\
    Chain pattern        & 0.58 & 67/53 & 0.53 & 0/0 \\
    Subcarr.\ pattern    & 0.63 & 17/0  & 0.65 & 0/0 \\
    Chain phase          & 0.32 & 100/100 & 0.50 & 0/0 \\
    2-band level$^\dagger$ & 0.68 & 0/0 & -- & -- \\
    \textbf{Consist.\ $\boldsymbol{r}$} & \textbf{0.81} & \textbf{83/20} & 0.74 & 50/0 \\
    \bottomrule
  \end{tabular}
\end{table}

\appsec{Budget and drift} Every error lies within two standard deviations of the budget of Eq.~\ref{eq:error}. Interpolation (Eq.~\ref{eq:aba}) leaves only the drift curvature, at most $\tfrac18\max|\ddot d|\,(t_r^+-t_r^-)^2$ per cycle (Fig.~\ref{fig:factorsapp}c).

{\looseness=-1 \appsec{Seating checks}\label{sec:phonemove} The two checks are complementary: $m$ detects large changes and $r$ small ones. For a channel change of relative size $\nu$ with component $\nu_\perp$ orthogonal to the previous normalised signature $\mathbf w_L$, $1-m\approx\nu_\perp^2/2$ is second order, while the level changes in first order, by up to $20\log_{10}(1+\nu)\approx8.7\,\nu$~dB. A displaced container changes the $a_i$ out of proportion to $\Delta y_{12,i}$, so $r$ (Eq.~\ref{eq:saltfit}) grows linearly with the displacement (Table~\ref{tab:seatchecks}b); a moved phone changes every $G_i$, so $1-m$ grows quickly. Carrying the low reference, the phone was shifted by up to 20~mm and rotated by up to 90$^\circ$ about its centre, returning to its mark between moves, where it reproduced the level.\par}

\appsec{Fill volume}\label{sec:volume} A volume error $\delta V$ alters every $a_i$ and adds $|\partial y/\partial V|\,\delta V$ to the step, and it changes the element proportions, so both checks respond: the signature rejects most errors of 30~ml (12\%) or more, and $r$ every error of 20~ml or more.

\appsec{Container type}\label{sec:containers} The container sets $\kappa$ (water--antenna distance, floor permittivity) but not its dependence on $x$, so the second reference absorbs it (Eq.~\ref{eq:twoanchor}). Of three other containers read at M1 (Fig.~\ref{fig:factorsapp}b), a transparent one of another make (T2) couples 20\% less than the standard T1; an opaque one reads several dB lower at the same sensitivity, a wall loss outside Eq.~\ref{eq:element}, and both checks reject its samples, which err by about 2~g/L; a small one leaves water outside the reactive near field, so its references differ by less than the noise, more than an order of magnitude below a covering container, and the coupling test ($S<0.1$~dB per g/L) refuses it. A new filling of T2 falls beyond the T1 thresholds although it reads correctly, so the thresholds are set once per container type.

{\looseness=-1 \appsec{Water temperature}\label{sec:temperature} Both loss terms change with temperature, in opposite directions: the Debye background through $\varepsilon_s(T)$ and $\tau(T)$, the ionic term through $\sigma(T)$ (\S\ref{sec:physics}), so $\partial\varepsilon''/\partial T=\partial\varepsilon''_{\mathrm D}/\partial T+\beta x/(4.7\,\omega\varepsilon_0)\approx-0.30+0.031\,x$ per $^\circ$C at 2.46~GHz and 23~$^\circ$C ($x$ in g/L). A reference--sample difference $\delta T$ equals $\delta x=(\partial\varepsilon''/\partial T)/(\partial\varepsilon''/\partial x)\,\delta T$, 0.19~g/L per $^\circ$C at low TDS. Both references and water of 4.0~g/L were captured at O2 cooling from about 60~$^\circ$C; with $T(t)$ from Newton's law and a thermometer, one $\kappa_T$ fitted to all three in $y(t)=A-\kappa_T\,\varepsilon''(x,T(t))$ is 2.4 times the ionic coupling (Fig.~\ref{fig:factors}c), raising the equivalence to about 0.45~g/L per $^\circ$C at low TDS (\S\ref{sec:factorsmain}). A single coupling for both loss terms, as Eq.~\ref{eq:nearfield} assumes, would give the ionic value; the larger $\kappa_T$ shows that temperature also acts outside $\varepsilon''$ (through $\varepsilon'$, for example), which the model omits. The equivalence is therefore empirical and depends on $x$: by the linearisation above, $\partial\varepsilon''/\partial T$ vanishes near 10~g/L.\par}

\appsec{Movement and traffic}\label{sec:integration}\label{sec:traffic} A moving person changes the $G_i$ but not the near-field load, adding variance in quadrature with the seating. Traffic from a second client was sent in alternate captures; traffic that persists through a reading cancels in its steps, and only traffic that starts between reference and sample can shift the level.

\section{Design choices}
\label{sec:choicesapp}

\begin{figure}[t]
  \centering
  \includegraphics[width=\columnwidth]{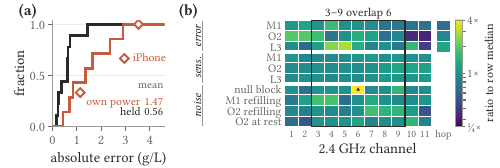}
  \caption{\textbf{Power and channel.} (a)~Error, M1, channel~11; (b)~ratio to the 11-channel median ($\blacktriangle$: above 4$\times$).}
  \label{fig:stockapp}
\end{figure}

{\looseness=-1 \appsec{Transmit power under channel switches}\label{sec:hopapp} Without a fixed transmit power, the uplink (Eq.~\ref{eq:links}) confounds the phone's power with absorption. We model power control as settling after switch $j$ to $P_{\mathrm{ph}}=P_0-\gamma\,y+u_j$ ($\gamma$: offset fraction of the absorption; $u_j$: settling offset), so a step reads $(1-\gamma)\Delta y+(u_u-u_r)$. On the home channel $u$ is fixed and the second reference absorbs $\gamma$ (\S\ref{sec:stock}); across switches $u_j$ changes per filling, which no reference removes (Pixel~5, Fig.~\ref{fig:stockapp}a), and $\gamma\to1$ leaves no step, which the coupling test refuses (iPhone~13 Pro Max). Hold mode sets $\gamma=u_j=0$, re-applying the power limit every 0.2~s, since a switch restores the driver's limit.\par}

{\looseness=-1 \appsec{Own power is stable while the water is unchanged}\label{sec:ownpower} With the high reference at rest on the Pixel~5 at O2 and held and own-power captures alternating, each after a reconnection, the own power lies a constant offset above the held power ($u_j$ fixed), repeatable within 0.15~dB and reproduced by a second hop run; its per-channel pattern, lower at the band edges, cancels in a step. When the solution changes, the offset changes by a different fraction of a dB per filling ($\gamma\neq0$), and the M1 samples err by 1.47~g/L on channel~11 and 1.60~g/L over the hop, against 0.56 and 0.34~g/L held.\par}

{\looseness=-1 \appsec{A single channel versus channel hopping}\label{sec:channels} A median over the hop helps only against noise that differs between channels. Let channel $c$ observe $\Delta y_c=(\kappa_c/\bar\kappa)\,\Delta y+s+n_c$, with a common seating step $s$ (s.d.\ $\sigma_s$), independent noise $n_c$ (s.d.\ $\sigma_c$) and sparse outliers; the median over $N$ channels has $\operatorname{var}\widehat{\Delta y}\approx\sigma_s^2+\frac{\pi}{2}\sigma_c^2/N$ and reduces only $\sigma_c$, whereas a repositioning shifts all channels together (Fig.~\ref{fig:null}e), $\kappa_c$ varies across the band far more than $1/f$ (Fig.~\ref{fig:stockapp}b, Eq.~\ref{eq:dedx}), and channels 3--9 overlap channel~6. Within a capture, the noise of the hop mean falls as $1/\sqrt N$ on both bands; between captures, the channel steps scatter about their median by $\sigma_c=0.21$~dB, contributing 0.08~dB to the 0.41~dB s.d.\ of consecutive null-block steps of the hop median. The coupling varies across the band by up to a factor of two between placements, interference occasionally raises one channel by several dB, and refillings scatter more on channels 3--9. On the M1 fillings of App.~\ref{sec:ownpower} the hop errs less; neither makes an incorrect screening decision.\par}

{\looseness=-1 \appsec{Integration time}\label{sec:inttime} For blocks of $T$ minutes of the series of App.~\ref{sec:integration}, with step noise $\delta_T$, separating $x_a<x_b$ at a midway threshold with one-sided error $\alpha$ requires $S_f\ge2z_{1-\alpha}\delta_T/(x_b-x_a)$, with $z_{1-\alpha}$ the standard normal quantile; at the plateau, 0.25 from 1.0~g/L at 5\% needs above 0.4~dB per g/L (Fig.~\ref{fig:factorsapp}d). At the class limits of 3--10~g/L, $x_b-x_a$ is several g/L, so the condition holds with 4~s of channel-11 reports per capture.\par}

{\looseness=-1 \appsec{Report and hold modes}\label{sec:reportmode} In report mode the AP transmits at fixed power and the app reads the RSSI, which carries the same $y$ (Eq.~\ref{eq:links}); a step of the high reference appeared nearly equally in the app's RSSI and in the driver's finer signal average. Hold mode\label{sec:deployapp} needs privileged access (Android Wi-Fi HAL transmit-power scenarios, or root), suiting vendor apps; the seating checks use the uplink CSI in every mode.\par}

\section{Development readings}
\label{sec:dev}

{\looseness=-1 \appsec{The in-place step}\label{sec:steps} An in-place increment $\delta x$ leaves $g$ unchanged, so the step gives $\kappa=-\Delta y/(\delta x\,\partial\varepsilon''/\partial x)$ (Eq.~\ref{eq:dedx}) free of seating noise; across four placements $\kappa_{2.4}$ varied far less than $\kappa_5$ (coefficient of variation 14\% against 38\%). The 2.4~GHz median, $\kappa=0.18$, gives the transferred sensitivity $S_{2.4}=0.28$~dB per g/L (Eq.~\ref{eq:estimator}); with the median coupling of the other placements, samples of 1.6--6.9~g/L err by a median 22\% at 2.4~GHz against 49\% at 5~GHz, which set the band. A carried coupling $\hat\kappa$ errs by $(\kappa/\hat\kappa-1)(x_u-x_r)$, several g/L between rooms (\S\ref{sec:three}), hence the second reference.\par}

\appsec{A calibrated reading and the container shape}\label{sec:swap} In identical 250~ml flat-bottomed containers, the step from tap water to water of 1.85~g/L matches the prediction with $S_{2.4}$ within 5\%, all four chains shifting alike ($m\approx1$), and Eq.~\ref{eq:estimator} errs by 4\%. The reactive near field decays within a fraction of a wavelength, faster at 5~GHz: two tall cups holding the water millimetres above the phone seat as consistently but give under half the predicted step at 2.4~GHz and none at 5~GHz (\S\ref{sec:nearfield-model}).

\appsec{Separate fillings}\label{sec:fills} The score keeps one filling's repositionings, in-place increments and accepted fillings above the signature threshold (Fig.~\ref{fig:null}f) and does not fall with the TDS difference (App.~\ref{sec:features}): it measures $g$, not $x$. In a home pilot block the check rejected the second reference; accepted pairs near the threshold deviate from prediction by $-0.26$ to $+0.30$~dB, rejected ones by up to $+2.0$~dB, which bounds the level error an accepted score allows.

\end{document}

%% file: figures/testbed.tex
\begin{tikzpicture}[x=1cm,y=1cm,font=\scriptsize,
  lab/.style={font=\scriptsize, text=black!80, inner sep=1pt, align=center}]
  \colorlet{aqW}{black!75}\colorlet{aqWl}{black!22}\colorlet{aqWd}{black!70}
  \colorlet{aqS}{black!75}\colorlet{aqSd}{black!85}
  \definecolor{aqRay}{HTML}{c65a3a} %
  \definecolor{aqInk}{HTML}{2b2a27}\definecolor{aqMut}{HTML}{6b6a64}
  \colorlet{rxA}{black!85}\colorlet{rxB}{black!65}\colorlet{rxC}{black!47}\colorlet{rxD}{black!30}
  \def\dx{0.52} %
  \begin{scope}[xshift=\dx cm]
  \draw[black!55, line width=0.6pt] (4.0,0) -- (6.6,0);
  \foreach \x in {4.12,4.26,...,6.62} \draw[black!22, line width=0.35pt] (\x,0) -- (\x-0.10,-0.09);
  \end{scope}
  \draw[black!75, fill=black!12, line width=0.4pt] (0.0,0) -- (2.1,0) -- (1.97,0.1) -- (0.13,0.1) -- cycle;
  \draw[aqInk, fill=aqInk, rounded corners=1.2pt] (0.2,0.1) rectangle (1.9,1.16);
  \fill[white] (0.27,0.17) rectangle (1.83,1.09);
  \foreach \k/\c in {0/rxA,1/rxB,2/rxC,3/rxD} {
    \pgfmathsetmacro{\b}{0.86 - 0.16*\k}
    \pgfmathsetmacro{\cc}{1.0 + 0.07*\k}
    \fill[white, domain=0.34:1.76, samples=60, smooth]
      plot (\x, {\b + 0.13*exp(-((\x-\cc)^2)/0.03) + 0.05*exp(-((\x-0.62)^2)/0.012) + 0.02*cos(900*\x + 60*\k)})
      -- (1.76,0.18) -- (0.34,0.18) -- cycle;
    \draw[\c, line width=0.55pt, domain=0.34:1.76, samples=60, smooth]
      plot (\x, {\b + 0.13*exp(-((\x-\cc)^2)/0.03) + 0.05*exp(-((\x-0.62)^2)/0.012) + 0.02*cos(900*\x + 60*\k)});
  }
  \node[lab, anchor=north] at (1.05,-0.13) {laptop: CSI log};
  \draw[black!55, line width=1.3pt, rounded corners=2.5pt] (2.1,0.05) -- (2.52+0.5*\dx,0.05) -- (2.52+0.5*\dx,1.54) -- (4.35+\dx,1.54);
  \node[lab, text=black!60, rotate=90, anchor=south] at (2.50+0.5*\dx,0.80) {Ethernet};
  \begin{scope}[xshift=\dx cm]
  \foreach \x/\c in {4.65/rxA,5.1/rxB,5.5/rxC,5.95/rxD}
    \draw[\c!85!black, fill=\c, line width=0.35pt, rounded corners=0.6pt] (\x-0.045,1.68) rectangle (\x+0.045,2.02);
  \draw[black!65, fill=black!5, line width=0.5pt, rounded corners=2pt] (4.35,1.38) rectangle (6.25,1.70);
  \fill[black!55] (6.08,1.49) circle (0.035);
  \node[lab, anchor=west, align=left] at (6.33,1.66) {commodity AP\\[-1pt]\textit{4 rx chains}};
  \draw[aqInk, fill=aqInk!90, rounded corners=0.8pt] (4.65,0) rectangle (5.95,0.15);
  \fill[white, opacity=0.25] (4.72,0.115) rectangle (5.88,0.135);
  \shade[top color=aqWl!35, bottom color=aqWl!85] (4.45,0.17) rectangle (6.15,0.47);
  \draw[white, opacity=0.7, line width=0.4pt] (4.47,0.47) -- (6.13,0.47);
  \draw[aqWd, line width=0.6pt, line join=round] (4.45,0.60) -- (4.45,0.17) -- (6.15,0.17) -- (6.15,0.60);
  \foreach \r/\o in {0.42/0.13,0.29/0.2,0.17/0.3}
    \fill[aqRay, opacity=\o] (5.75,0.22) ellipse ({\r} and {0.55*\r});
  \fill[aqRay] (5.75,0.075) circle (0.035);
  \node[lab, anchor=north] at (5.3,-0.13) {phone};
  \node[lab, anchor=west, align=left] at (6.25,0.52) {water sample};
  \node[lab, anchor=west, align=left, text=aqSd] at (6.25,0.17) {loss $\propto\varepsilon''(\sigma,T)$};
  \draw[{Stealth[length=1.5mm]}-{Stealth[length=1.5mm]}, aqW, line width=0.85pt] (5.3,0.55) -- (5.3,1.33);
  \node[lab, anchor=east, align=right] at (5.22,0.96) {Wi-Fi link};
  \end{scope}
\end{tikzpicture}

%% file: figures/pipeline.tex
\begin{tikzpicture}[font=\footnotesize, >={Stealth[length=1.5mm]}, node distance=3.2mm and 5mm]
  \definecolor{aqW}{HTML}{2f63a8}\definecolor{aqWd}{HTML}{1d3f6e}
  \definecolor{aqInk}{HTML}{2b2a27}\definecolor{aqMut}{HTML}{6b6a64}\definecolor{aqBg}{HTML}{f4f3ef}
  \definecolor{aqEdge}{HTML}{bdb8ad}\definecolor{aqOnce}{HTML}{e6e4dd}\definecolor{aqRule}{HTML}{9b9991}
  \tikzset{
    box/.style={draw=aqEdge, fill=white, sharp corners, align=center, line width=0.4pt,
                minimum height=7.8mm, inner xsep=2.6pt, inner ysep=1.2pt, text=aqInk}, %
    once/.style={box, draw=aqInk, dash pattern=on 1.6pt off 1.2pt, line width=0.7pt}, %
    res/.style={box, draw=aqInk, line width=0.8pt},
    lk/.style={->, draw=aqInk, line width=0.5pt},
    alab/.style={font=\scriptsize\itshape, text=aqMut, inner sep=1.5pt},
  }
  \newcommand{\sub}[1]{\\[-0.5pt]{\scriptsize\color{aqMut}#1}}
  \newcommand{\lane}[3]{%
    \begin{scope}[on background layer]
      \draw[aqRule, dash pattern=on 1.6pt off 1.6pt, line width=0.6pt] #1 rectangle #2; %
    \end{scope}
    }

  \node[box] (ka) {Keep-alive\sub{100 UDP/s to phone}};
  \node[box, right=6.5mm of ka] (ph) {Phone\sub{own transmit power}}; %
  \node[box, right=6.5mm of ph] (mon) {Access point\sub{CSI + RSSI, 4 rx chains}};
  \node[box, right=of mon] (col) {Host\sub{reports over Ethernet}};
  \node[box, right=9mm of col] (agc) {Level from RSSI\sub{Eq.~(\ref{eq:agc})}};
  \node[box, right=of agc] (msk) {Outliers out\sub{${>}6$~dB from median}}; %
  \draw[lk] (ka) -- node[alab, above] {data} (ph);
  \draw[->, draw=aqW, line width=0.6pt, decorate,
        decoration={snake, amplitude=0.4mm, segment length=1.7mm, post length=1.4mm}]
    (ph) -- node[alab, above=0.6mm, text=aqWd] {ACK} (mon);
  \draw[lk] (mon) -- (col);
  \draw[lk] (col) -- (agc);
  \draw[lk] (agc) -- (msk);

  \def\rg{7.3mm}
  \node[box, below=7mm of ka.south west, anchor=north west] (run)
    {Identical containers, one mark\sub{reference, sample, reference; 2nd ref.}}; %
  \node[box, right=\rg of run] (pair) {Step $\Delta y$\sub{Eqs.~(\ref{eq:paired}), (\ref{eq:aba})}};
  \node[box, right=\rg of pair] (gate) {Seating checks\sub{$m$, Eq.~(\ref{eq:gate}); $r$, Eq.~(\ref{eq:saltfit})}};
  \node[once, right=\rg of gate] (kap) {$\kappa_f$ in place\sub{$\Delta y_{12}$; coupling test, Tab.~\ref{tab:failures}}};
  \node[res, anchor=east] (st) at (msk.east |- run) {$\hat x_u = x_1+(x_2{-}x_1)\Delta y/\Delta y_{12}$\sub{Eq.~(\ref{eq:twoanchor}), 2.4~GHz ch.~11}};
  \draw[lk] (run) -- (pair);
  \draw[lk] (pair) -- (gate);
  \draw[lk] (gate) -- (kap);
  \draw[lk] (kap) -- (st);
  \draw[lk, rounded corners=0pt] (msk.south) -- ++(0,-3.5mm) -| (run.north);

  \lane{($(ka.south west)+(-0.16,-0.16)$)}{($(col.north east)+(0.16,0.16)$)}
       {acquire: the phone only acknowledges (\S\ref{sec:acquisition})}
  \lane{($(agc.south west)+(-0.16,-0.16)$)}{($(msk.north east)+(0.16,0.16)$)}
       {prepare (\S\ref{sec:artefacts})}
  \lane{($(run.south west)+(-0.16,-0.16)$)}{($(st.north east)+(0.16,0.16)$)}
       {read: calibration against a reference (\S\ref{sec:reading})}
\end{tikzpicture}